\documentclass{article}

\usepackage[margin={5pc,4.5pc}]{geometry}
\usepackage[american]{babel}
\usepackage{amsthm}
\usepackage{amssymb}
\usepackage{mathrsfs}
\usepackage{prftree}
\usepackage{fdsymbol}
\usepackage{multicol}
\usepackage{nac}

\title{A Note on Antitone Connections}

\author{Ferruccio Guidi\\
\small{Department of Computer Science and Engineering}\\
\small{University of Bologna, Bologna, Italy}\\
\small{\emph{ferruccio.guidi@unibo.it}}%
}

\begin{document}

\maketitle

\begin{abstract}

This report presents an arrangement of our unpublished drafts on
the additive fragment of Sambin basic logic extended with quantifiers.
We include a sound and complete semantics based on Galois connections,
which we use to prove two main properties of this logic:
a cut elimination theorem and a quantifier elimination theorem.
The proof technique we are proposing here
takes substantial advantage of the symmetry
that Galois connections allow us to establish between
the truth value and the falsity value of a formula.

\end{abstract}

\tableofcontents

\section{Introduction}\seclabel{IN}

This report (whose acronym is NAC \#2)
presents an arrangement of our unpublished drafts:
``Galois connections on the basic pair'' (GCT \#2),
``Basic logic: from reflection and symmetry to semantics'' (RSS \#4),
``Basic pairs as semantics for the conjunctive fragment of the calculus BS'' (BTS \#1),
``The full Herbrand's theorem in intuitionistic logic
proved through phase spaces and formal topologies'' (FHT \#1),
``Quantifier elimination in intuitionistic logic:
a semantic proof based on formal topologies'' (IQE \#2),
and ``Galois connections revisited'' (GCR \#3),
that grounded the relational semantics of Sambin basic logic \cite{Mac01}.

We denote the truth value of a formula with a closed subset as in \cite{Sam95}.
However, our contribution is to derive two closure operators
from an antitone connection \cite{Bir48}
instead of just one closure operator from a pretopology.
Thus, we have a natural way to consider both
the truth value and the falsity value of a formula.
The symmetry arising between these values
is aligned with the principles that inspire basic logic and,
most importantly, simplifies the presentation of the proofs
in which the relational semantics is involved.
We show this point in \secref{CO}.

We can provide a formal justification for our approach.
If $\TV{}{C}$ and $\FV{}{C}$ denote
the truth value and the falsity value of a formula $C$,
both belonging to a partially ordered class,
then the validity of the sequent $A \Yld B$ corresponds to the condition:
$\TV{}{A} \le \TV{}{B}$ and $\FV{}{B} \le \FV{}{A}$.
Our point is to exploit the symmetry that emerges when
$\TV{}{A} \le \TV{}{B}$ iff $\FV{}{B} \le \FV{}{A}$.
In that case, the functions $\UU$ and $\DD$ such that
$\UU \TV{}{C} = \FV{}{C}$ and $\DD \FV{}{C} = \TV{}{C}$
must satisfy: $\TV{}{A} \le \DD \FV{}{B}$ iff $\FV{}{B} \le \UU \TV{}{A}$.
Therefore, they must be the links of an antitone connection,
of which both $\TV{}{C}$ and $\FV{}{C}$ are closed elements.

To make this report self-contained,
we recall partially ordered classes, complete inf-semilattices,
and closure operators in \secref{CL}.
We discuss antitone connections in \secref{AC}
and polarities in \secref{BP}.
Our original contents are in \secref{AF}, where we use antitone connections to
build a sound and complete semantics for a version of the additive
fragment of basic logic extended with first-order quantifiers.
In \secref{CE} we prove, following \cite{Oka02},
a cut-elimination theorem for an equivalent version of that calculus.
Finally, in \secref{QE} we prove a quantifier-elimination theorem.
Our conclusions are in \secref{CO}, and
we discuss other minor topics in the appendices.

We were inspired mainly by phase spaces as a semantics for linear logic \cite{Gir87}.
We recall that a phase space is a structure $\Tuple{X, \PTimes, \POne, \PBot}$
where $X$ is a set, $\PBot \SLE X$, and $\Tuple{X, \PTimes, \POne}$ is a commutative monoid.
Setting
$V_1 \PTimes V_2 \eqdef \Subset{x_1 \PTimes x_2}{x_1 \SIn V_1 \MAND x_2 \SIn V_2}$ and
$V\PO \eqdef \Subset{x \in X}{x \PTimes V \SLE \PBot}$ for $V_1,V_2,V \SLE X$, one proves
$V_1 \SLE V_2\PO \MIFF V_1 \PTimes V_2 \SLE \PBot \MIFF V_2 \SLE V_1\PO$.
In fact, a self-polarity for which both links are $V \mapsto V\PO$
arises from $\Tuple{X, X, \R}$ when $x_1 \R x_2 \eqdef x_1 \PTimes x_2 \SIn \PBot$.

In \cite{Mac01} we see that a monoid with any relation gives
a sound semantics to linear constants, conjunctions and disjunctions.
The relation emerging from phase spaces allows, among other things,
to deal with linear implication.

More generally, an inf-semilattice $\Tuple{\X, \le, \MAnd}$
with a distinguished element $x_0 \in \X$ and
a function $\MNot$ of type $\X \to \X$ is $x_0$-pseudo-complemented \cite{Bir48} when
$x_1 \le \MNot x_2$ iff $x_1 \MAnd x_2 \le x_0$ for each $x_1,x_2 \in X$.
In this case an antitone self-connection for which both links are
$x \mapsto \MNot x$ immediately arises since $\MAnd$ is commutative.

Not surprisingly, the formulae of linear logic are $\LBot$-pseudo-complemented
given that $A \Yld \LNot B$ iff $A \LTimes B \Yld \LBot$.

Another source of inspiration was
the polarity emerging from a basic pair \cite{Sam25} because of complementation.

\section{Closure Operators}\seclabel{CL}

Closure operators play a central role
in the semantics of Sambin basic logic.
We recall them in this short section.

\begin{definition}
A partially ordered class is a structure $\Tuple{\X, \le}$
where $\X$ is a class equipped with an implied equivalence relation $=$
and $\le$ is a binary relation on $\X$ satisfying the next postulates.
\begin{itemize}
\item
antisymmetry:
$\MALL{x_1\in\X} \MALL{x_2\in\X}
x_1 \le x_2 \MAND x_2 \le x_1 \MIMPLY x_1 = x_2$;
\item
reflexivity:
$\MALL{x\in\X}
x \le x$;
\item
transitivity:
$\MALL{x_1\in\X} \MALL{x\in\X} \MALL{x_2\in\X}
x_1 \le x \MAND x \le x_2 \MIMPLY x_1 \le x_2$.
\end{itemize}
\end{definition}

\begin{definition}
$\Tuple{X, \le}$ is an inf-semilattice when
there is a function $\MAnd$ of type $\X \to \X \to \X$ such that:
\begin{equation}
x \le x_1 \MAnd x_2 \MIFF x \le x_1 \MAND x \le x_2.
\end{equation}
In a complete inf-semilattice
the function $\MAll$ can take any set-indexed family of arguments.
The empty family is allowed in any case;
thus, there exists $\MTop \eqdef \MAll \MEmpty$ that satisfies $\MALL{x\in\X} x \le \MTop$.

Conversely, $\Tuple{X, \le}$ is a sup-semilattice when
there is a function $\MOr$ of type $\X \to \X \to \X$ such that:
\begin{equation}
x_1 \MOr x_2 \le x \MIFF x_1 \le x \MAND x_2 \le x.
\end{equation}
In a complete sup-semilattice
the function $\MEx$ can take any set-indexed family of arguments.
The empty family is allowed in any case;
thus, there exists $\MBot \eqdef \MEx \MEmpty$ that satisfies $\MALL{x\in\X} \MBot \le x$.
\end{definition}

We recall that a set is a class that can have restrictions
justified by philosophical reasons.
For example, according to dynamic constructivism \cite{Sam25}
a set must be inductively generated.

If $X$ is a set, then $\Parts X$ will denote the class of its subsets.

\begin{definition}\deflabel{CLIXS}
$\Tuple{\X, \le, \MAnd}$ is an implicative structure when
there is a function $\MImp$ of type $\X \to \X \to \X$ such that:
\begin{equation}
\MALL{x_1\in\X}\MALL{x_2\in\X}\MALL{x_3\in\X}
x_3 \le x_2 \MImp x_1 \MIFF x_3 \MAnd x_2 \le x_1. 
\end{equation}
Conversely, $ \Tuple{\X, \le, \MOr} $ is an exclusive structure when
there is a function $\MXcl$ of type $\X \to \X \to \X$ such that:
\begin{equation}
\MALL{x_3\in\X}\MALL{x_2\in\X}\MALL{x_1\in\X}
x_1 \MXcl x_2 \le x_3 \MIFF x_1 \le x_2 \MOr x_3. 
\end{equation}
\end{definition}

\begin{proposition}\thlabel{CLSI}
If $X$ is a set, then $\Parts X$ gets an implicative structure
by defining implication as:
\begin{equation}
\MALL{V_1\SLE X}\MALL{V_2\SLE X}\quad
V_1 \SImp V_2 \quad \eqdef \quad \Subset{x \in X}{\Subset{}{x} \SAnd V_1 \SLE V_2}.
\end{equation}
\end{proposition}

\begin{proof}
$V \SLE V_1 \SImp V_2$ iff
$\Subset{}{x} \SAnd V_1 \SLE V_2$ for each $x \SIn V$ iff
$\SEx_{x \SIn V} (\Subset{}{x} \SAnd V_1) \SLE V_2$ iff
$(\SEx_{x \SIn V} \Subset{}{x}) \SAnd V_1 \SLE V_2$ iff
$V \SAnd V_1 \SLE V_2$.
\end{proof}

Thus, we can define the complement of $V \SLE X$ as $\SNot V \eqdef V \SImp \MEmpty$.

\begin{definition}
In $\Tuple{X, \le}$ a function $\C$ of
type $\X \to \X$ is a closure operator when:
\begin{equation}\eqlabel{CLc}
\MALL{x_1\in\X}\MALL{x_2\in\X} x_1 \le \C x_2 \MIFF \C x_1 \le \C x_2.
\end{equation}
Moreover, $x$ is closed when $\C x \le x$.\\
Conversely, a function $\K$ of
type $\X \to \X$ is an interior operator when:
\begin{equation}\eqlabel{OPc}
\MALL{x_1\in\X}\MALL{x_2\in\X} \K x_1 \le x_2 \MIFF \K x_1 \le \K x_2.
\end{equation}
Moreover, $x$ is open when $x \le \K x$.
\end{definition}

The next lemma shows an alternative presentation of \eqref{CLc} and \eqref{OPc}.

\begin{proposition}\thlabel{CLE}
\eqref{CLc} and \eqref{OPc} are equivalent to the conjunction of the propositions below:
\begin{enumerate}
\item\itlabel{CLE}{A}
$\C$ is extensive: $x \le \C x$;
\item\itlabel{CLE}{B}
$\C$ is isotone: if $x_1 \le x_2$ then $\C x_1 \le \C x_2$;
\item\itlabel{CLE}{C}
$\C x$ is closed: $\C \C x \le \C x$;
\item\itlabel{CLE}{D}
$\K$ is shrinking: $\K x \le x$;
\item\itlabel{CLE}{E}
$\K$ is isotone: if $x_1 \le x_2$ then $\K x_1 \le \K x_2$;
\item\itlabel{CLE}{F}
$\K x$ is open: $\K x \le \K \K x$.
\end{enumerate}
\end{proposition}

\begin{proof}\
\begin{itemize}
\item
\eqref{CLc} right to left implies \itref{CLE}{A}:
substitute $x$ for $x_1$ and $x_2$ in \eqref{CLc};
\item
\itref{CLE}{A} and \eqref{CLc} left to right imply \itref{CLE}{B}:
if $x_1 \le x_2$ then $x_1 \le \C x_2$ and then $\C x_1 \le \C x_2$;
\item
\eqref{CLc} left to right implies \itref{CLE}{C}:
substitute $\C x$ for $x_1$ and $x$ for $x_2$ in \eqref{CLc};
\item
\itref{CLE}{A} implies \eqref{CLc} right to left;
\item
\itref{CLE}{B} and \itref{CLE}{C} imply \eqref{CLc} left to right:
if $x_1 \le \C x_2$ then $\C x_1 \le \C \C x_2$ and then $\C x_1 \le \C x_2$.
\item
The conditions for $\K$ follow the same pattern.
\end{itemize}
\end{proof}

\begin{definition}
The closure operator $\C$ is injective when:
\begin{equation}
\C x_1 \le \C x_2 \MIMPLIES x_1 \le x_2.
\end{equation}
\end{definition}

\begin{proposition}\thlabel{CLP}
The closure operator $\C$ is surjective iff it is injective.
\end{proposition}

\begin{proof}
From left to right:
$ x_1 \le \C x_1 \le \C x_2 \le x_2 $ since $x_2$ is closed.
From right to left:
$ \C \C x \le \C x $ from \thitref{CLE}{C} implies $ \C x \le x $.
\end{proof}

When $\Tuple{X, \le}$ is an inf-semilattice $\C$ respects $\MAnd$ in the following sense.

\begin{proposition}\thlabel{CLA}
If $x_1$ and $x_2$ are closed with respect to $C$, then so is $x_1 \MAnd x_2$.
\end{proposition}

\begin{proof}
Assuming $\C x_1 \le x_1$ and $\C x_2 \le x_2$ we must prove
$\C (x_1 \MAnd x_2) \le x_1 \MAnd x_2$
that is $\C (x_1 \MAnd x_2) \le x_1$ and $\C (x_1 \MAnd x_2) \le x_2$.
First clause: $x_1 \MAnd x_2 \le x_1$ implies $\C (x_1 \MAnd x_2) \le \C x_1$
and then $\C (x_1 \MAnd x_2) \le x_1$.
The second clause is proved in the same way.
\end{proof}

It is straightforward to extend this statement to a complete inf-semilattice
and to see that $\MTop$ is closed.

\begin{proposition}\thlabel{CLS}\
\begin{enumerate}
\item\itlabel{CLS}{A}
When $\Tuple{X, \le}$ is an inf-semilattice
$\C (x_1 \MAnd x_2) \le \C x_1 \MAnd \C x_2$;
\item\itlabel{CLS}{B}
When $\Tuple{X, \le}$ is a sup-semilattice
$\C x_1 \MOr \C x_2 \le \C (x_1 \MOr x_2)$.
\end{enumerate}
\end{proposition}

\begin{proof}
The claims come from
$x_1 \MAnd x_2 \le x_1$, $x_1 \MAnd x_2 \le x_2$,
$x_1 \le x_1 \MOr x_2$, $x_2 \le x_1 \MOr x_2$ and
\thitref{CLE}{B}.
\end{proof}

A closure operator induces a partial order that \cite{Sam95} terms a precover.

\begin{definition}
The precover induced by $\C$ on $\Tuple{\X, \le}$
is the binary relation $\Cov$ we define by:
\begin{equation}
(x_1 \Cov x_2) \eqdef (x_1 \le \C x_2).
\end{equation}
\end{definition}

\begin{proposition}
The precover $\Cov$ is a partial order on $\X$ that extends $\le$ in fact:
\begin{enumerate}
\item
if $x_1 \le x_2$ then $x_1 \Cov x_2$;
\item
if $x_1 \Cov x$ and $x \Cov x_2$ then $x_1 \Cov x_2$.
\end{enumerate}
\end{proposition}

\begin{proof}\
\begin{enumerate}
\item
We use \thitref{CLE}{A}.
Notice that the claim implies $x \Cov x$.
\item
We use \thitref{CLE}{B} and \thitref{CLE}{C}.
\end{enumerate}
\end{proof}

A corollary of \thitref{CLS}{B} is the next.

\begin{proposition}
if $ x_1 \Cov x_2 $ and $ x_3 \Cov x_4 $
then $ x_1 \MOr x_3 \Cov x_2 \MOr x_4 $.
\end{proposition}

\begin{proof}
The premises yield
$x_1 \MOr x_3 \le \C x_2 \MOr \C x_4$ then \thitref{CLS}{B} applies.
\end{proof}

Notice that similar results hold for an interior operator $\K$.

\section{Antitone Connections}\seclabel{AC}

Our starting point is an antitone Galois connection \cite{Bir48}, or simply a connection,
which is a very simple algebraic structure that satisfies an internal symmetry.

\begin{definition}\deflabel{AC}
A connection is a structure:
\begin{equation}\eqlabel{ACs}
\G \eqdef \Tuple{\X, \le_\X, \Y, \le_\Y, \UU, \DD}
\end{equation}
where $ \Tuple{\X, \le_\X} $ and $ \Tuple{\Y, \le_\Y} $
are two partially ordered classes,
$ \UU $ and $ \DD $ are two unary functions,
the connection's links,
of type $ \X \to \Y $ and $ \Y \to \X $ respectively,
such that:
\begin{equation}\eqlabel{ACc}
\MALL{x \in \X}\MALL{y \in \Y}
y \le_\Y \UU x \MIFF x \le_\X \DD y.
\end{equation}
Therefore, it is convenient to define the shorthand relation between $\X$ and $\Y$:
\begin{equation}\eqlabel{ACr}
x \R y \qquad \eqdef \qquad x \le_\X \DD y \qquad \MIFF \qquad y \le_\Y \UU x.
\end{equation}
Moreover, $ \G $ is a self connection when $ \Tuple{\Y, \le_\Y} $ is $ \Tuple{\X, \le_\X} $.
\end{definition}

Notice that \eqref{ACc} is a symmetric condition
in the sense that it remains unchanged
swapping $ \X $ and $ \Y $, $ x $ and $ y $, $ \UU $ and $ \DD $.

The next lemma shows an alternative presentation of \eqref{ACc}.

\begin{proposition}\thlabel{ACE}
\eqref{ACc} is equivalent to the conjunction of the four propositions below:
\begin{enumerate}
\item\itlabel{ACE}{A}
$ x \le_\X \DD \UU x $;
$ y \le_\Y \UU \DD y $;
\item\itlabel{ACE}{B}
if $ x_1 \le_\X x_2 $ then $ \UU x_2 \le_\Y \UU x_1 $;
if $ y_1 \le_\Y y_2 $ then $ \DD y_2 \le_\X \DD y_1 $.
\end{enumerate}
\end{proposition}

\begin{proof}\
\begin{itemize}

\item
\eqref{ACc} implies \itref{ACE}{A} (first and second):
substitute $ \UU x $ for $ y $ in \eqref{ACc} to get the first one
and $ \DD y $ for $ x $ to get the second one.

\item
\eqref{ACc} implies \itref{ACE}{B} (first and second):
the first one is obtained from $ x_1 \le_\X x_2 $ and $ x_2 \le_\X \DD \UU x_2 $
that yield $ x_1 \le_\X \DD \UU x_2 $ and so $ \UU x_2 \le_\X \UU x_1 $ as wanted;
the second one is proved symmetrically.

\item
\itref{ACE}{A} and \itref{ACE}{B} imply \eqref{ACc}:
assume $ y \le_\Y \UU x $, then $ \DD \UU x \le_\X \DD y $,
that yields $ x \le_\X \DD y $;
the converse is proved symmetrically.

\end{itemize}
\end{proof}

Connections can be extended to homomorphic partially ordered classes.

\begin{proposition}\thlabel{ACI}
if $ \Tuple{\W, \le_\W} $ is a partially ordered class,
$ \J $ of type $ \Y \to \W $ and $ \I $ of type $ \W \to \Y $
are two isotone functions such that:
\begin{equation}
\I \J y \le_\Y y, \qquad \J \I w \le_\W w
\end{equation}
then there exist two functions
$ \UU_\W $ of type $ \X \to \W $ and $ \DD_\W $ of type $ \W \to \X $
such that  $ \Tuple{\X, \le_\X, \W, \le_\W, \UU_\W, \DD_\W} $
is a connection.
\end{proposition}

\begin{proof}
Setting $ \UU_\W x \eqdef \J \UU x $ and $ \DD_\W w \eqdef \DD \I w $ we have:
$ w \le \UU_\W x $ iff $ w \le \J \UU x $ iff $ \I w \le \UU x $ iff
$ x \le \DD \I w $ iff $ x \le \DD_\W w $ and this proves the claim.
\end{proof}

The notion of a morphism between connections
is derived from the general notion of a morphism between algebraic structures
given in \cite{Bir48}.

\begin{definition}\deflabel{ACH}
The connection
$ \H \eqdef \Tuple{\V, \le_\V, \W, \le_\W, \UU_\H, \DD_\H} $
is homomorphic to $ \G $ defined above when
there exist two isotone functions
$ \I $ of type $ \X \to \V $ and $ \J $ of type $ \Y \to \W $ such that:
\begin{equation}\eqlabel{ACm}
\J \UU x =_\W \UU_\H \I x, \qquad \I \DD y =_\V \DD_\H \J y.
\end{equation}
\end{definition}

It is easy to see that with this definition,
the class of connections becomes a category in the sense of \cite{McL78},
but investigating the consequences of this fact
goes far beyond the scope of the present report.

The main statement of this section is that we can provide
a closure operator on each side of $ \G $.

\begin{proposition}\thlabel{ACC}
Setting $ \C_\X x \eqdef \DD \UU x $ and $ \C_\Y y \eqdef \UU \DD y $ we have:
\begin{enumerate}
\item\itlabel{ACC}{A}
the functions $ \C_\X $ of type $ \X \to \X $
and $ \C_\Y $ of type $ \Y \to \Y $
are closure operators;
\item\itlabel{ACC}{B}
$ x $ is closed in $ \X $
iff $ x = \DD y $ for some $ y \in \Y $,
and symmetrically for $ \Y $;
\item\itlabel{ACC}{C}
If $x_1$ is closed in $\X$ then $\UU x_1 \le_\Y \UU x_2$ implies $x_2 \le_\X x_1$
and symmetrically for $y_1$ closed in $\Y$.
\item\itlabel{ACC}{D}
if $ x $ is closed in $ \X $ and $ y $ is closed in $ \Y $ we have:
$ \UU x \le_\Y y $ iff $ \DD y \le_\X x $.
\end{enumerate}
\end{proposition}

\begin{proof}\
\begin{enumerate}
\item
To see that $ \C_\X $ is a closure operator, we verify:
$x_1 \le_\X \C_\X x_2$ iff $\C_\X x_1 \le_\X \C_\X x_2$ that is
$ x_1 \le_\X \DD \UU x_2 $ iff $ \UU x_2 \le_\Y \UU x_1 $ iff
$ \DD \UU x_1 \le_\X \DD \UU x_2 $ because of \thref{ACE};
the case of $ \C_\Y $ is treated in the same way.
\item
$ \DD \UU \DD y \le_\X \DD y $ and $ \UU \DD \UU x \le_\Y \UU x $
come from \thref{ACE};
now take $ x $ closed in $ \X $ then $ x =_\X \DD \UU x $
and we conclude by setting $ y \eqdef \UU x $.
\item
$\UU x_1 \le_\Y \UU x_2$ implies $x_2 \le_X \DD \UU x_1$ by \thref{ACE}
so $x_2 \le_X x_1$ since $x_1$ is closed;
the case of $y_1$ is similar.
\item
From left to right:
if $ \UU x \le_\Y y $ then $ \DD y \le_\X \DD \UU x $ by \thitref{ACE}{B}
and then $ \DD y \le_\X x $ since $ x $ is closed;
from right to left is similar.
\end{enumerate}
\end{proof}

An immediate consequence of \thitref{ACC}{B} is that
$ \UU $ and $ \C_\Y $ are concurrent and so are $ \DD $ and $ \C_\X $.
This is to say that $\UU$ and $\C_\Y$ have the same image in $\Y$,
while $\DD$ and $\C_\X$ have the same image in $\X$,
Thus we write $ \UU \X = \C_\Y \Y $ and $ \DD \Y = \C_\X \X $.
Also notice that because of \thitref{ACC}{D},
the functions $ \UU $ and $ \DD $ restricted to closed elements
satisfy \eqref{ACc} with respect to the partial orders $ \ge_\X $ and $ \ge_\Y $.

The previous theorem can be conversed by the next result,
where we use $\SIn$ to denote subclass membership according to
\cite{SV98} and we use $\eqext$ to denote extensional equality.

\begin{proposition}
If $ \Tuple{\X, \le_\X, \C_\X} $ and $ \Tuple{\Y, \le_\Y, \C_\Y} $
are two partially ordered classes with closure operators
and $ \I $ of type $ \X \to \Y $ and $ \J $ of type $ \Y \to \X $
are two functions mapping closed elements to closed elements such that:
\begin{equation}
\MALL{x\SIn\C_\X \X} \MALL{y\SIn\C_\Y \Y}\qquad
y \le_\Y \I x \MIFF x \le_\X \J y \qquad \MAND \qquad y \ge_\Y \I x \MIFF x \ge_\X \J y
\end{equation}
then there exist $ \UU $ and $ \DD $
such that $ \Tuple{\X, \le_\X, \Y, \le_\Y, \UU, \DD} $ is a connection
whose closure operators are $ \C_\X $ and $ \C_\Y $.
\end{proposition}

\begin{proof}
Setting $ \UU x \eqdef \I \C_\X x $ and $ \DD y \eqdef \J \C_\Y y $,
it is easy to see that $ \UU \eqext \I $ in $\C_\X \X$
in fact $ \UU \C_\X x =_\Y \I \C_\X \C_\X x =_\Y \I \C_\X x $
and similarly for $ \J $;
furthermore $ \UU x $ is closed in $ \Y $ so
$ \C_\Y \UU x =_\Y \UU x $ that yields $ \DD \UU x =_\X \J \I \C_\X x =_\X \C_\X x $.
Thus $ \DD \UU $ is a closure operator so $ x \le_\X \DD \UU x $;
moreover $ x_1 \le_\X x_2 $ implies $ \UU x_2 \le_\Y \UU x_1 $
and \eqref{ACc} holds because of \thref{ACE}.
\end{proof}

Thus we characterize the closure operators definable by a connection
as those which are dual isomorphic.

According to \cite{Ore44} $ \G $ is perfect when
$ \C_\X $ and $ \C_\Y $ are surjective.
\thref{CLP} provides a criterion for perfection.

When the partial orders of $ \G $ have a semilattice structure,
we can prove the following results.

\begin{proposition}\thlabel{ACL}

Let $\F$ be a set-indexed family of elements of $\X$, then:

\begin{enumerate}

\item\itlabel{ACL}{A}
if $ \MEx \F $ exists in $ \X $ then $ \MAll \UU \F $ exists in $ \Y $
and $ \MAll \UU \F =_\Y \UU \MEx \F $;

\item
if $ \MAll \F $ exists in $ \X $ and $ \MEx \UU \F $ exists in $ \Y $
then $ \MEx \UU \F \le_\Y \UU \MAll \F $;

\item
if $ \MBot $ is the infimum of $ \X $ then $ \UU \MBot $ is the supremum of $ \Y $;

\item\itlabel{ACL}{D}
if $ \MTop $ is the supremum of $ \X $ and $ y $ is closed in $ \Y $
then $ \UU \MTop \le_\Y y $.

\end{enumerate}

The same properties hold exchanging $ \X $, $ \Y $ and $ \UU $, $ \DD $.

\end{proposition}

\begin{proof}\

\begin{enumerate}

\item
The claim is
$ y \le_\Y \UU \MEx \F $ iff $ \MALL{x \SIn \F} y \le_\Y \UU x $
and we have $ y \le_\Y \UU \MEx \F $ iff $ \MEx \F \le_\X \DD y $ iff
$\MALL{x \SIn \F} x \le_\X \DD y $ iff $ \MALL{x \SIn \F} y \le_\Y \UU x $.

\item
The claim is $ \MALL{x \SIn \F} \UU x \le_\Y \UU \MAll \F $
and holds because $ \MALL{x \SIn \F} \MAll \F \le_\X x $.

\item
If $ y \in Y $, then $ \MBot \le_\X \DD y $, so $ y \le_\Y \UU \MBot $.

\item
If $ y \in Y $, then $ \DD y \le_\X \MTop $,
so $ \UU \MTop \le_\Y \UU \DD y $, which gives $ \UU \MTop \le_\Y y $
since $y$ is closed.

\end{enumerate}

\end{proof}

\itref{ACL}{D} asserts that
$ \UU \MTop $ is the infimum of the closed elements of $ \Y $.

\begin{proposition}\thlabel{ACS}
If $\Tuple{X, \le, \MBot, \UU, \DD}$ is a self connection with infimum
then these conditions are equivalent:

\begin{enumerate}

\item\itlabel{ACS}{A}
if $ x \in \X $ and $ x \le \UU x $ then $ x = \MBot $;

\item\itlabel{ACS}{B}
if $ x \in \X $ then $ x \MAnd \UU x $ exists and $ x \MAnd \UU x = \MBot $.

\end{enumerate}
\end{proposition}

\begin{proof}
\itref{ACS}{B} is:
$ y \le x $ and $ y \le \UU x $ implies $ y \le \MBot $;
now $ y \le \UU x $ iff $ x \le \UU y $ so $ y \le \UU y $
which yields $ y = \MBot $;
the converse holds because $ x \le \UU x $ iff $ x \MAnd \UU x = x $.
\end{proof}

\begin{proposition}\thlabel{ACPC}
The precover relations derived from the closure operators satisfy:
\begin{enumerate}
\item\itlabel{ACPC}{A}
$ x_1 \Cov_\X x_2 $ iff $ \UU x_2 \le_\Y \UU x_1 $;
\item\itlabel{ACPC}{B}
$ y_1 \Cov_\Y y_2 $ iff $ \DD y_2 \le_\X \DD y_1 $.
\end{enumerate}
\end{proposition}

\begin{proof}
Both claims come directly from \eqref{ACc}.
\end{proof}

\begin{proposition}\thlabel{ACIX}
$ \Tuple{\X, \MOr, \Cov_\X} $ has an exclusive structure iff
$ \Tuple{\Y, \MAnd, \le_\Y} $ has an implicative structure on its closed elements.
\end{proposition}

\begin{proof}
The left claim is:
$(x_1 \MXcl x_2) \Cov_\X x_3 \MIFF x_1 \Cov_\X (x_2 \MOr x_3)$
that By \thref{ACPC} is:
\begin{equation}\eqlabel{ACXa}
\UU x_3 \le_\Y \UU (x_1 \MXcl x_2) \MIFF \UU (x_2 \MOr x_3) \le_\Y \UU x_1
\end{equation}
while the right claim is:
\begin{equation}\eqlabel{ACXb}
\UU x_3 \le_\Y (\UU x_2 \MImp \UU x_1) \MIFF (\UU x_3 \MAnd \UU x_2) \le_\Y \UU x_1.
\end{equation}
Now the equivalence between \eqref{ACXa} and \eqref{ACXb} lies in \thitref{ACL}{A}.
\begin{itemize}
\item
\eqref{ACXa} implies \eqref{ACXb}:
define $ (\UU x_2 \MImp \UU x_1) \eqdef \UU (x_1 \MXcl x_2) $.
\item
\eqref{ACXb} implies \eqref{ACXa};
as we assume $ \UU x_2 \MImp \UU x_1 $ is closed,
$ (\UU x_2 \MImp \UU x_1) = \UU \DD (\UU x_2 \MImp \UU x_1) $;
now define $ (x_1 \MXcl x_2) \eqdef \DD (\UU x_2 \MImp \UU x_1) $.
\end{itemize}
\end{proof}

\section{Polarities}\seclabel{BP}

An important class of connections arises from binary relations on sets
using the following construction \cite{Bir48}.

\begin{proposition}\thlabel{BPPP}
Let $\R$ be a binary relation on two sets $X$ and $Y$.
For $x \in X$, $y \in Y$, $V \SLE X$, $W \SLE Y$ define:
\begin{itemize}
\item
$\U x \eqdef \Subset{y \in Y}{x \R y}$ (upward cone),
\quad
$\D y \eqdef \Subset{x \in X}{x \R y}$ (downward cone);
\item
$\U V \eqdef \SEx_{x \SIn V} \U x$ (basic $\diamond$ operator),
\quad
$\D W \eqdef \SEx_{y \SIn W} \D y$ (basic extension),
\item
$\UU V \eqdef \SAll_{x \SIn V} \U x$,
\quad
$\DD W \eqdef \SAll_{y \SIn W} \D y$;
\item
$\UUU V \eqdef \Subset{y \in Y}{\D y \SLE V}$ (basic restriction),
\quad
$\DDD W \eqdef \Subset{x \in X}{\U x \SLE W}$ (basic $\Box$ operator);
\item
$V \R W \quad \eqdef \quad \MALL{x \SIn V} \MALL{y \SIn W} x \R y$.
\end{itemize}
Then the structure $\B \equiv \Tuple{\Parts X, \SLE, \Parts Y, \SLE, \UU, \DD}$
is a connection that we term the (positive) polarity on $\Tuple{X, Y, \R}$.
\end{proposition}

\begin{proof}
According to \eqref{ACc} we prove
$W \SLE \UU V \MIFF V \R W \MIFF V \SLE \DD W$ by noticing that
all three claims expand to $\MALL{x \SIn V} \MALL{y \SIn W} x \R y$.
\end{proof}

Thus,
$\UU V = \Subset{y \in Y}{V \R y} = \Subset{y \in Y}{V \SLE \D y}$ and
$\DD W = \Subset{x \in X}{x \R W} = \Subset{x \in X}{W \SLE \U x}$.
On the other hand,
$\U V = \Subset{y \in Y}{V \SOL \D y}$ and
$\D W = \Subset{x \in X}{W \SOL \U x}$
where $\SOL$ means the intersection is inhabited.

The converse of \thref{BPPP} holds as well.

\begin{proposition}\thlabel{BPi}
If $X$ and $Y$ are two sets
and $\G \equiv \Tuple{\Parts X, \SLE, \Parts Y, \SLE, \UU, \DD}$ is a connection, then:
\begin{enumerate}
\item\itlabel{BPi}{A}
$\UU U = \SAll_{x \SIn U} \UU \Subset{}{x}$ and
$\DD V = \SAll_{y \SIn V} \DD \Subset{}{y}$;
\item\itlabel{BPi}{B}
$\G$ is a polarity.
\end{enumerate}
\end{proposition}

\begin{proof}\
\begin{enumerate}
\item
The claims follow directly from \thitref{ACL}{A}
knowing that $U = \SEx_{x\SIn U}\Subset{}{x}$
and $V = \SEx_{y\SIn V}\Subset{}{y}$.
\item
Defining $x \R y$ as $x \SIn \DD \Subset{}{y}$ iff $y \SIn \UU \Subset{}{x}$,
we have
$\U x = \Subset{y \in Y}{y \SIn \UU \Subset{}{x}} = \UU \Subset{}{x}$
and, in the same way, $\D y = \DD \Subset{}{y}$.
Then \itref{BPi}{A} concludes.
\end{enumerate}
\end{proof}

\begin{proposition}\thlabel{BPC}
The closure operators of a polarity take the form:
\begin{equation}
\DD \UU V = \SAll_{y \in Y} \Subset{\D y}{V \SLE \D y}
\qquad\MAND\qquad
\UU \DD W = \SAll_{x \in X} \Subset{\U x}{W \SLE \U x}.
\end{equation}
\end{proposition}

\begin{proof}
First claim:
$y \SIn \UU V$ iff
$\Subset{}{y} \SLE \UU V$ iff
$V \SLE \DD \Subset{}{y}$ iff
$V \SLE \D y$;
second claim: we follow the same pattern.
\end{proof}

\begin{definition}\deflabel{BPP}
The polarity $\B$ is proper when
$\U x \SLT Y$ and $\D y \SLT X$ for each $x \in X$ and $y \in Y$.
Here $\SLT$ denotes the proper subset relation.
\end{definition}

The next result links this property with $\MEmpty$ being closed.

\begin{proposition}\thlabel{BPP}
The polarity $\B$ is proper iff $\MEmpty$ is closed in both $\Parts X$ and $\Parts Y$.
\end{proposition}

\begin{proof}
$\MEmpty$ closed in $\Parts X$ means $\MEmpty = \C_X \MEmpty = \DD Y$ by \thref{BPC}.
Now $ x \SIn \DD Y $ is equivalent to $ Y = \U x $,
which means that $\B$ is not proper.
Clearly, for $\MEmpty$ closed in $\Parts Y$, we follow the same pattern.
\end{proof}

The case in which $\B$ is a self-polarity deserves to be further investigated.

\begin{definition}\deflabel{BPI}
If $\Tuple{X, \R}$ is a partially ordered set then
$V \SLE X$ is an ideal \cite{Bir48} when it is downward-closed:
\begin{equation}\eqlabel{BPI}
\MALL{x_1 \in X} \MALL{x_2 \in X}
x_1 \le x_2 \MAND x_2 \SIn V \MIMPLY x_1 \SIn V.
\end{equation}
Moreover, the principal ideal generated by $x \in X$ is the downward cone $\PI x$.
\end{definition}

Notice that in \cite{Bir48} an ideal $V$ is defined closed when $\DD \UU V \SLE V$,
which, in fact, is a closure condition.

The next result (first \itref{BPS}{K})
shows that the function $\Fun{x} \PI x$ is isotone and injective.

\begin{proposition}\thlabel{BPS}
If $Y = X$, that is if $\B$ is a self-polarity, the following holds for cones:
\begin{enumerate}
\item\itlabel{BPS}{A}
if $\R$ is reflexive then $\UU \D x \SLE \U x$ and $\DD \U x \SLE \D x$;
\item\itlabel{BPS}{B}
if $\R$ is transitive then $\U x \SLE \UU \D x$ and $\D x \SLE \DD \U x$;
\item\itlabel{BPS}{C}
if $\R$ is a partial order then $\UU \D x = \U x$ and $\DD \U x = \D x$;
\item\itlabel{BPS}{D}
if $\R$ has meets $\MAnd$ and joins $\MOr$, also infinite, then
$\D (x_1 \MAnd x_2) = \D x_1 \SAnd \D x_1$ and
$\U (x_1 \MOr x_2) = \U x_1 \SAnd \U x_1$;
\item\itlabel{BPS}{E}
$\R$ is symmetric iff $\MALL{x \in X} \D x = \U x$;
\item\itlabel{BPS}{F}
$\R$ is antireflexive iff $\MALL{U \SLE X} U \SLE \UU U \MIMPLIES U = \MEmpty$,
that is \thitref{ACS}{A};
\item\itlabel{BPS}{G}
if $\R$ is antireflexive then $\B$ is proper;
\item\itlabel{BPS}{H}
if $\R$ is a partial order then $\DD V$ is an ideal;
\item\itlabel{BPS}{I}
if $\R$ is reflexive then
$\PI x_1 \SLE \PI x_2$ or $\U x_2 \SLE \U x_1$ implies $x_1 \R x_2$;
\item\itlabel{BPS}{J}
if $\R$ is transitive then
$x_1 \R x_2$ implies $\PI x_1 \SLE \PI x_2$ and $\U x_2 \SLE \U x_1$;
\item\itlabel{BPS}{K}
if $\R$ is a partial order, then
$x_1 \R x_2$ iff $\PI x_1 \SLE \PI x_2$ iff $\U x_2 \SLE \U x_1$.
\end{enumerate}
\end{proposition}

\begin{proof}
We show the first three claims; the second three are symmetric.
\begin{enumerate}
\item
$\R$ reflexive implies $x \in \D x$ that is $\Subset{}{x} \SLE \D x$,
thus $\UU \D x \SLE \UU \Subset{}{x}$ that is $\UU \D x \SLE \U x$.
\item
$y \SIn \UU \D x \MIFF \MALL{z\in X} z \R x \MIMPLIES z \R y$, while
$y \SIn \U x \MIFF x \R y$;
thus the claim is immediate.
\item
The claim is an immediate consequence of \itref{BPS}{A} and \itref{BPS}{B}.
\item
We prove the first claim as follows.
For the second claim, we follow the same pattern.\\
$x \SIn \D (x_1 \MOr x_2)$ iff $x \R x_1 \MAnd x_2$ iff
$x \R x_1$ and $x \R x_2$ iff $ x \SIn \D x_1$ and $ x \SIn \D x_2$
iff $x \SIn \D x_1 \SAnd \D x_1$.
\item
Take $x\in X$ then
$\R$ is symmetric iff $\MALL{y\in X} y \R x \MIFF x \R y$ iff $\D x = \U x$.
\item
$x \R x$ iff $x \SIn \U x$ iff $\Subset{}{x} \SLE \UU \Subset{}{x}$.
So, for each $x \SIn U$, the premise $U \SLE \UU U = \SAll_{y\SIn U} \U y$ yields
the contradiction $x \SIn \U x$, thus $x\SIn\MEmpty$.
Conversely, if $U \SLE \UU U$ implies $U\SLE\MEmpty$ then
for $U \eqdef \Subset{}{x}$
we get the contradiction $\Subset{}{x}\SLE\MEmpty$ if $x \R x$ holds.
\item
Take $x \in X$, if $\R$ is antireflexive then
both $\U x$ and $\D x$ do not contain $x$.
\item
We check \eqref{BPI}:
$x_1 \R x_2$ and $x_2 \R V$ imply $x_1 \R V$ by transitivity.
\item
First claim:
$x_1 \R x_1$ iff $x_1 \SIn \PI x_1$ implies $x_1 \SIn \PI x_2$ iff $x_1 \R x_2$;
the second claim is symmetric.
\item
First claim:
$x \SIn \PI x_1$ iff $x \R x_1$ implies $x \R x_2$ iff $x \SIn \PI x_2$;
the second claim is symmetric.
\item
The claim comes immediately from \itref{BPS}{I} and \itref{BPS}{J}.
\end{enumerate}
\end{proof}

Eventually, we can set a representation theorem for connections on sets
in the form of \thitref{BPA}{C}.

\begin{definition}\deflabel{BPA}
If $X$ and $Y$ are sets and
$\G \eqdef \Tuple{X, \le_X, Y, \le_Y, \UU_\G, \DD_\G}$ is a connection then
the polarity $\B_\G = \Tuple{\Parts X, \SLE, \Parts Y, \SLE, \UU_\B, \DD_\B}$ associated to $\G$
is the one derived from the relation $\R$ that we define in \eqref{ACr}.
\end{definition}

\begin{proposition}\thlabel{BPA}
Under the assumptions of \defref{BPA},
if $\PI_X x$ and $\PI_Y y$
are the principal ideals generated by $x \in X$ and $y \in Y$, then:
\begin{enumerate}
\item\itlabel{BPA}{A}
$\UU_\B \PI_X x = \PI_Y \UU_\G x$ and $\DD_\B \PI_Y y = \PI_X \DD_\G y$;
\item\itlabel{BPA}{B}
the pair of functions $\Tuple{\Fun{x} \PI_X x, \Fun{y} \PI_Y y}$ is
an injective homomorphism from $\G$ to $\B_\G$, see \defref{ACH};
\item\itlabel{BPA}{C}
a connection on sets is isomorphic to
a polarity restricted to principal ideals.
\end{enumerate}
\end{proposition}

\begin{proof}\
\begin{enumerate}
\item
First claim:
$y\SIn \UU_\B \PI_X x$ iff
$\PI_X x \SLE \D_\B y = \Subset{z\in X}{z \le_\X \DD_\G y} = \PI_X \DD_\G y$
iff (by \thitref{BPS}{K})
$x \le_X \DD_\G y$ iff
$y \le_Y \UU_\G x$ iff
$y \SIn \PI_Y \UU_\G x$;
second claim: we follow the same pattern.
These claims state that $\UU_\B$ and $\DD_\B$
map principal ideals to principal ideals.
\item
The condition for the homomorphism is \itref{BPA}{B},
while injectivity comes from \thitref{BPS}{K}.
\item
The claim follows immediately from \itref{BPA}{B} and \itref{BPA}{A}.
\end{enumerate}
\end{proof}

Eventually, we define the negative polarity on $\Tuple{X, Y, \R}$.

\begin{proposition}\thlabel{BPNP}
With the conventions of \thref{BPPP},
the structure $\B^{\SNot} \equiv \Tuple{\Parts X, \SLE, \Parts Y, \SLE, \SNot \U, \SNot \D}$
is a connection that we term the negative polarity on $\Tuple{X, Y, \R}$
since it emerges from subset complementation.
\end{proposition}

\begin{proof}
Firstly, we prove $\D W \SOL V$ iff $\U V \SOL W$.
From left to right:
if $x \SIn\D W$ and $x \SIn V$,
there exists $y \SIn W$ such that $x \SIn \D y$ that is $y \SIn \U x$,
leading to $\U x \SOL W$, which implies $\U V \SOL W$;
the other direction is symmetric.

Then our claim is
$V \SLE \SNot \D W$ iff $W \SLE \SNot \U V$ that is
$\D W \SLE \SNot V$ iff $\U V \SLE \SNot W$ that is
$\D W \SAnd V \SLE \MEmpty$ iff $\U V \SAnd W \SLE \MEmpty$.
Thus, contraposition concludes.
\end{proof}

The links of this connection have equivalent forms,
in fact: $\SNot \U V = \UUU \SNot U$ and $\SNot \D W = \DDD \SNot W$.

The topological interpretation of the operators $\U$, $\D$, $\UUU$, $\DDD$ \cite{Sam25}
fully justifies their significance.

\section {A Sound and Complete Semantics}\seclabel{AF}

In this section, we use connections
to build a sound and complete semantics
for a version of additive basic logic extended with quantifiers.
We denote this extension with $\AF$ (additive fragment)
and we define it as follows.

\begin{definition}\deflabel{AFL}
The language of the calculus $\AF$ includes the following.

\begin{itemize}
\item
The set $\Trm$ of terms (metavariables: $t$, $u$, $v$, $w$) built inductively from:
\begin{itemize}
\item
variables:
$z_0$, $z_1$ $\ldots$ (metavariables: $x$, $y$, $z$);
\item
function symbols of any arity, including $0$:
$\I_0$, $\I_1$ $\ldots$ (metavariables: $\I_n$).
\end{itemize}
\item
The set $\Frm$ of formulae (metavariables: $A$, $B$, $C$) built inductively from:
\begin{itemize}
\item
positive relation symbols of any arity including $0$:
$\P_0$, $\P_1$ $\ldots$ (metavariables: $\P_n$);
\item
negative relation symbols of any arity including $0$:
$\Q_0$, $\Q_1$ $\ldots$ (metavariables: $\Q_n$);
\item
logical constants: $\LTop$, $\LZero$;
\item
logical binary connectives: $\LAmp$, $\LPlus$;
\item
logical first order quantifiers: $\LAll{}$, $\LEx{}$.
\end{itemize}
\item
Sequents of the form $A \Yld B$.
\end{itemize}

We define the free variables of a formula as expected
keeping into account that $z$ is bound in $\LAll{z}C$ and $\LEx{z}C$
and we denote with $C\WO{z}$ a formula in which $z$ is not free.
Moreover, $\alpha$-conversion on formulae is defined as expected as well, and
$\Subst{t}{x}C$ denotes the substitution without captures
of $t$ for all free instances of $x$ in $C$.

We adapt the rules of the calculus $\AF$ from \cite{SBF00}.
\begin{itemize}
\item
Structural rules:
\begin{itemize}
\item
identity: $C \Yld C$;
\item
cut: if $A \Yld C$ and $C \Yld B$ then $A \Yld B$;
\item
right substitution:
if $A\WO{x} \Yld B$ then $\MALL{t\in\Trm} A\WO{x} \Yld \Subst{t}{x}B$;
\item
left substitution:
if $A \Yld B\WO{x}$ then $\MALL{t\in\Trm} \Subst{t}{x}A \Yld B\WO{x}$.
\end{itemize}
\item
Logical rules derived from definitional equations:
\begin{itemize}
\item
truth: $A \Yld \LTop$ iff true;
\item
falsity: $\LZero \Yld B$ iff true;
\item
conjunction: $A \Yld B_1 \LAmp B_2$ iff $A \Yld B_1$ and $A \Yld B_2$;
\item
disjunction: $A_1 \LPlus A_2 \Yld B$ iff $A_1 \Yld B$ and $A_2 \Yld B$;
\item
universal quantification:
$A\WO{x} \Yld \LAll{x}B$ iff $\MALL{t\in\Trm} A\WO{x} \Yld \Subst{t}{x}B$;
\item
existential quantification:
$\LEx{x}A \Yld B\WO{x}$ iff $\MALL{t\in\Trm} \Subst{t}{x}A \Yld B\WO{x}$.
\end{itemize}
An elimination will refer to the left-to-right implication of these equations,
whereas an introduction will refer to their right-to-left implication.
\end{itemize}
\end{definition}

We want to stress that the cut rule and the substitution rules
are essential to prove that this calculus has an equivalent
presentation based on inference figures \cite{CPGc} as we show in \secref{CE}.

The next step is to define a model for $\AF$ using a set and a
connection between two complete inf-semilattices,
which we regard as the world of truth and the world of falsity.
In particular, as we will see,
the syntactical model will emerge from a self-polarity.
In the following we will use the Kleene star $\S$ improperly
to denote tuples or sets of tuples of appropriate length.

\begin{definition}\deflabel{AFM}
A model $\M$ for $\AF$ consists of:
\begin{itemize}
\item
the domain: a set $\Dom$ (metavariables: $d$);
\item
the world of truth: a complete inf-semilattice $\Tuple{\X, \le_\X, \MAll_\X}$;
\item
the world of falsity: a complete inf-semilattice $\Tuple{\Y, \le_\Y, \MAll_\Y}$;
\item
the links between the worlds:
two functions $\UU$ and $\DD$ such that $\G^\M \eqdef \Tuple{\X, \le_\X, \Y, \le_\Y, \UU, \DD}$
is a connection;
\item
the functions:
$\I^\M_n$ of type $\Dom\S \to \Dom$, each of the arity of the symbol $\I_n$;
\item
the positive relations:
$\P^\M_n$ of type $\Dom\S \to \X$, each of the arity of the symbol $\P_n$;
\item
the negative relations:
$\Q^\M_n$ of type $\Dom\S \to \Y$, each of the arity of the symbol $\Q_n$.
\end{itemize}
Moreover we say that a pair of elements $\Tuple{x, y}$ is valid in $\M$ when
$x \R y$ according to \eqref{ACr}.
\end{definition}

It is possible to interpret a sequent of $\AF$ in a model
so that a provable sequent is valid in every model.

\begin{definition}\deflabel{AFI}
An assignment $\EV$ is a function from variables to elements of $\Dom$.
Moreover $\EV\Ext{x}{d}$ denotes the function we define by:
$\EV\Ext{x}{d}x \eqdef d$ and $\EV\Ext{x}{d}y \eqdef \EV y$ if $y \neq x$.

The evaluation $\EE{\EV}$ of a term or of an atomic formula
with respect to an assignment $\EV$ proceeds as follows:

\begin{itemize}
\item
on variables: $\EE{\EV} x \eqdef \EV x \in \Dom$;
\item
on function symbols: $\EE{\EV} \I_n t\S \eqdef \I^\M_n \EE{\EV} t\S \in \Dom$;
\item
on positive relation symbols: $\EE{\EV} \P_n t\S \eqdef \P^\M_n \EE{\EV} t\S \in \X$;
\item
on negative relation symbols: $\EE{\EV} \Q_n t\S \eqdef \Q^\M_n \EE{\EV} t\S \in \Y$.
\item
on truth: $\EE{\EV}\LTop \eqdef \MTop_\X \in \X$;
\item
on falsity: $\EE{\EV}\LZero \eqdef \MTop_\Y \in \Y$.
\end{itemize}

On the one hand the truth value $\TV{\EV}{C}$ of a formula $C$
is a closed element of $\X$, the world of truth.
On the other hand the falsity value $\FV{\EV}{C}$ of a formula $C$
is a closed element of $\Y$, the world of falsity.
In particular:

\begin{itemize}
\item
on positive atomic formulae:
if $\EE{\EV}B \in \X$ then
$\FV{\EV}{B} \eqdef \UU \EE{\EV}B$ and
$\TV{\EV}{B} \eqdef \DD \FV{\EV}{B} = \C_\X \EE{\EV}B$;
\item
on negative atomic formulae:
if $\EE{\EV}A \in \Y$ then
$\TV{\EV}{A} \eqdef \DD \EE{\EV}A$ and
$\FV{\EV}{A} \eqdef \UU \TV{\EV}{A} = \C_\Y \EE{\EV}A$;
\item
on conjunction:
$\TV{\EV}{B_1 \LAmp B_2} \eqdef \TV{\EV}{B_1} \MAnd \TV{\EV}{B_2}$ and
$\FV{\EV}{B_1 \LAmp B_2} \eqdef \UU \TV{\EV}{B_1 \LAmp B_2}$;
\item
on disjunction:
$\FV{\EV}{A_1 \LPlus A_2} \eqdef \FV{\EV}{A_1} \MAnd \FV{\EV}{A_2}$ and
$\TV{\EV}{A_1 \LPlus A_2} \eqdef \DD \FV{\EV}{A_1 \LPlus A_2}$;
\item
on universal quantification:
$\TV{\EV}{\LAll{x}B} \eqdef \MAll_{d\in\Dom} \TV{\EV\Ext{x}{d}}{B}$ and
$\FV{\EV}{\LAll{x}B} \eqdef \UU \TV{\EV}{\LAll{x}B}$;
\item
on existential quantification:
$\FV{\EV}{\LEx{x}A} \eqdef \MAll_{d\in\Dom} \FV{\EV\Ext{x}{d}}{A}$ and
$\TV{\EV}{\LEx{x}A} \eqdef \DD \FV{\EV}{\LEx{x}A}$.
\end{itemize}
Eventually, we interpret the sequent $A \Yld B$
as the pair $\Tuple{\TV{\EV}{A}, \FV{\EV}{B}}$.
\end{definition}

Firstly, we state that this definition is good.

\begin{proposition}\thlabel{AFV}
For every formula $A$, $B$, $C$ and for every assignment $\EV$ we have:
\begin{enumerate}
\item\itlabel{AFV}{A}
$\TV{\EV}{C}$ is closed in $\X$ and $\FV{\EV}{C}$ is closed in $\Y$;
\item\itlabel{AFV}{B}
$\FV{\EV}{C} =_\Y \UU \TV{\EV}{C}$ and $\TV{\EV}{C} =_\X \DD \FV{\EV}{C}$;
\item\itlabel{AFV}{C}
$\TV{\EV}{A} \R \FV{\EV}{B}$ iff
$\TV{\EV}{A} \le_\X \TV{\EV}{B}$ iff
$\FV{\EV}{B} \le_\Y \FV{\EV}{A}$;
\item\itlabel{AFV}{D}
$x \SIn \TV{\EV}{B}$ iff $\FV{\EV}{B} \SLE \U x$
and
$y \SIn \FV{\EV}{A}$ iff $\TV{\EV}{A} \SLE \D y$;
\item\itlabel{AFV}{E}
if $C$ is atomic then $\EE{\EV}\Subst{t}{x}C = \EE{\EV\Ext{x}{\EE{\EV}t}}C$;
\item\itlabel{AFV}{F}
$\TV{\EV}{\Subst{t}{x}C} =_\X \TV{\EV\Ext{x}{\EE{\EV}t}}{C}$
iff
$\FV{\EV}{\Subst{t}{x}C} =_\Y \FV{\EV\Ext{x}{\EE{\EV}t}}{C}$;
\item\itlabel{AFV}{G}
$\TV{\EV}{\Subst{t}{x}C} =_\X \TV{\EV\Ext{x}{\EE{\EV}t}}{C}$
and
$\FV{\EV}{\Subst{t}{x}C} =_\Y \FV{\EV\Ext{x}{\EE{\EV}t}}{C}$.
\end{enumerate}
\end{proposition}

\begin{proof}\
\begin{enumerate}
\item
The claims hold because of \thref{CLA} and \thitref{ACC}{B}.
\item
Given \itref{AFV}{A}, \eqref{ACc} and \thitref{ACC}{D} imply
$\FV{\EV}{C} =_\Y \UU \TV{\EV}{C}$ iff $\TV{\EV}{C} =_\X \DD \FV{\EV}{C}$.
Now two cases are possible:
ether $\FV{\EV}{C} \eqdef \UU \TV{\EV}{C}$ or $\TV{\EV}{C} \eqdef \DD \FV{\EV}{C}$.
\item
The claim is a consequence of \itref{AFV}{B}.
\item
We prove the first claim invoking \itref{AFV}{B}, the second one is symmetric.\\
$x \SIn \TV{\EV}{B}$ iff $\Subset{}{x} \SLE \DD \FV{\EV}{B}$ iff
$\FV{\EV}{B} \SLE \UU \Subset{}{x}$ iff $\FV{\EV}{B} \SLE \U x$.
\item
We proceed by cases:
\begin{itemize}
\item
for $C$ in which $x$ is not free:
the claim is immediate whether $C$ is a term or a formula;
\item
for variables:
$ \EE{\EV}\Subst{t}{x}x
= \EE{\EV}t
= \EV\Ext{x}{\EE{\EV}t}x
= \EE{\EV\Ext{x}{\EE{\EV}t}}x
$;
\item
for function symbols, positive relation symbols and negative relation symbols:\\
$ \EE{\EV} \Subst{t}{x} \I_n t\S
= \EE{\EV} \I_n \Subst{t}{x} t\S
= \I^\M_n \EE{\EV} \Subst{t}{x} t\S \eqih
  \I^\M_n \EE{\EV\Ext{x}{\EE{\EV}t}} t\S
= \EE{\EV\Ext{x}{\EE{\EV}t}} \I_n t\S
$.
\end{itemize}
\item
The claim comes directly from \itref{AFV}{B}.
\item
We proceed by cases;
when we consider a bound variable $y$, we set
$t\Prime \eqdef x$ if $y = x$ or else $t\Prime \eqdef t$:
\begin{itemize}
\item
for truth of a positive atomic formula
and falsity of a negative atomic formula
we consider \itref{AFV}{E}:\\
$\TV{\EV}{\Subst{t}{x}C} =_\X
 \C_X \EE{\EV} \Subst{t}{x}C =_\X
 \C_X \EE{\EV\Ext{x}{\EE{\EV}t}}C =_\X
 \TV{\EV\Ext{x}{\EE{\EV}t}}{C}
$;
\item
for falsity of a positive atomic formula
and truth of a negative atomic formula
we invoke \itref{AFV}{F};
\item
for truth of conjunction and falsity of disjunction:\\
$\TV{\EV}{\Subst{t}{x}(B_1 \LAmp B_2)} =_\X
 \TV{\EV}{(\Subst{t}{x}B_1) \LAmp (\Subst{t}{x}B_1)} =_\X
 \TV{\EV}{\Subst{t}{x}B_1} \MAnd_\X \TV{\EV}{\Subst{t}{x}B_2} \eqih_\X\\
 \TV{\EV\Ext{x}{\EE{\EV}t}}{B_1} \MAnd_\X \TV{\EV\Ext{x}{\EE{\EV}t}}{B_2} =_\X
 \TV{\EV\Ext{x}{\EE{\EV}t}}{B_1 \LAmp B_1}
$;
\item
for falsity of conjunction and truth of disjunction
we invoke \itref{AFV}{F};
\item
for truth of universal quantification and falsity of existential quantification:\\
$\TV{\EV}{\Subst{t\WO{y}}{x}\LAll{y}B} =_\X
 \TV{\EV}{\LAll{y}\Subst{t\Prime\WO{y}}{x}B} =_\X
 \MAll_{d\in\Dom}\TV{\EV\Ext{y}{d}}{\Subst{t\Prime\WO{y}}{x}B} \eqih_\X\\
 \MAll_{d\in\Dom}\TV{\EV\Ext{y}{d}\Ext{x}{\EE{\EV\Ext{y}{d}}t\Prime\WO{y}}}{B} =_\X
 \MAll_{d\in\Dom}\TV{\EV\Ext{y}{d}\Ext{x}{\EE{\EV}t\Prime\WO{y}}}{B} =_\X\\
 \MAll_{d\in\Dom}\TV{\EV\Ext{x}{\EE{\EV}t\WO{y}}\Ext{y}{d}}{B} =_\X
 \TV{\EV\Ext{x}{\EE{\EV}t\WO{y}}}{\LAll{y}B}
$\\
because $\EV\Ext{x}{\EE{\EV}x} \eqext_\Dom e$ so
$\EV\Ext{y}{d}\Ext{x}{\EE{\EV}t\Prime} \eqext_\Dom \EV\Ext{x}{\EE{\EV}t}\Ext{y}{d}$;
\item
for falsity of universal quantification and truth of existential quantification
we invoke \itref{AFV}{F}.
\end{itemize}
\end{enumerate}
\end{proof}

When we are considering a polarity,
the values of a formula are intersections of cones.

\begin{proposition}\thlabel{AFVP}
If $\G^\M$ is a polarity on two sets $X$ and $Y$ then
for every $C$ and $\EV$:
\begin{enumerate}
\item\itlabel{AFVP}{A}
$\MEX{V \SLE X} \MEX{W \SLE Y} \qquad
\TV{\EV}{C} = \SAll_{y \SIn W} \D y \qquad \MAND \qquad \FV{\EV}{C} = \SAll_{x \SIn V} \U x
$;
\item\itlabel{AFVP}{B}
$\TV{\EV}{A_1 \LPlus A_2} = \C_X (\TV{\EV}{A_1} \SOr \TV{\EV}{A_2})$
and
$\FV{\EV}{B_1 \LAmp B_2} = \C_Y (\FV{\EV}{B_1} \SOr \FV{\EV}{B_2})$;
\item\itlabel{AFVP}{C}
$\TV{\EV}{\LEx{x}A} = \C_X \SEx_{d\in\Dom} \TV{\EV\Ext{x}{d}}{A}$ and
$\FV{\EV}{\LAll{x}B} = \C_Y \SEx_{d\in\Dom} \FV{\EV\Ext{x}{d}}{B}$;
\item\itlabel{AFVP}{D}
if $\R$ is reflexive then
$\D x \SLE \TV{\EV}{C}$ implies $\FV{\EV}{C} \SLE \U x$ and
$\U x \SLE \FV{\EV}{C}$ implies $\TV{\EV}{C} \SLE \D x$;
\item\itlabel{AFVP}{E}
if $\R$ is transitive then
$\FV{\EV}{C} \SLE \U x$ implies $\D x \SLE \TV{\EV}{C}$ and
$\TV{\EV}{C} \SLE \D x$ implies $\U x \SLE \FV{\EV}{C}$;
\item\itlabel{AFVP}{F}
if $\R$ is a partial order, then
$\D x \SLE \TV{\EV}{C}$ iff $\FV{\EV}{C} \SLE \U x$ and
$\U x \SLE \FV{\EV}{C}$ iff $\TV{\EV}{C} \SLE \D x$;
\item\itlabel{AFVP}{G}
if $\R$ is a partial order, then
$\D x = \TV{\EV}{C}$ iff $\FV{\EV}{C} = \U x$.
\end{enumerate}
\end{proposition}

\begin{proof}\
\begin{itemize}
\item
\itref{AFVP}{A} is a consequence of \thitref{AFV}{A} and \thref{BPC}.
\item
\itref{AFVP}{B} and \itref{AFVP}{C} come from \thitref{ACL}{A}
because in a polarity $\SEx \F$ exists.
\item
For \itref{AFVP}{D} we invoke \thitref{AFV}{B} and \thitref{BPS}{A};
first claim:
$\D x \SLE \TV{\EI}{C}$ implies $\FV{\EI}{C} = \UU \TV{\EI}{C} \SLE \UU \D x \SLE \U x$;
second claim: we follow the same pattern.
\item
For \itref{AFVP}{E} we invoke \thitref{AFV}{B} and \thitref{BPS}{B};
first claim:
$\FV{\EI}{C} \SLE \U x$ implies $\D x \SLE \DD \U x \SLE \DD \FV{\EI}{C} = \TV{\EI}{C}$;
second claim: we follow the same pattern.
\item
\itref{AFVP}{F} comes immediately from \itref{AFVP}{D} and \itref{AFVP}{E}.
\item
\itref{AFVP}{G} comes combining the two parts of \itref{AFVP}{F}.
\end{itemize}
\end{proof}

At this point we can establish a soundness theorem.

\begin{proposition}\thlabel{AFS}
if a sequent $A \Yld B$ is provable in $\AF$
then $\TV{\EV}{A} \R \FV{\EV}{B}$ holds for every model $\M$ and $\EV$.
\end{proposition}

\begin{proof}
We show that the structural rules and the logical rules of $\AF$
are valid using \thitref{AFV}{C}.
\begin{itemize}
\item
Identity:
$\TV{\EV}{C} \le_\X \TV{\EV}{C}$.
\item
Cut:
$\TV{\EV}{A} \le_\X \TV{\EV}{C}$ and
$\TV{\EV}{C} \le_\X \TV{\EV}{B}$ then
$\TV{\EV}{A} \le_\X \TV{\EV}{B}$.
\item
Right substitution:
if $\TV{\EV}{A\WO{x}} \le_\X \TV{\EV}{B}$ for every $\EV$ and $t\in\Trm$ then
$\TV{\EV}{A\WO{x}} =_\X
 \TV{\EV\Ext{x}{\EE{\EV}t}}{A\WO{x}} \le_\X
 \TV{\EV\Ext{x}{\EE{\EV}t}}{B} =_\X
 \TV{\EV}{\Subst{t}{x}B}
$ by \thitref{AFV}{G}.
\item
Left substitution:
we proceed on falsity values following the pattern of right substitution.
\item
Truth:
$\TV{\EV}{A} \le_\X \MTop_\X \le_\X \C_\X \MTop_\X$.
\item
Falsity:
we proceed on falsity values following the pattern of truth.
\item
Conjunction:
$\TV{\EV}{A} \le_\X \TV{\EV}{B_1} \MAnd \TV{\EV}{B_2}$ iff
$\TV{\EV}{A} \le_\X \TV{\EV}{B_1}$ and
$\TV{\EV}{A} \le_\X \TV{\EV}{B_2}$.
\item
Disjunction:
we proceed on falsity values following the pattern of conjunction.
\item
Universal quantification, left to right:
for every $t$ we have
$\TV{\EV}{A\WO{x}} \le_\X \MAll_{d\in\Dom}\TV{\EV\Ext{x}{d}}{B} \le_\X
 \TV{\EV\Ext{x}{\EE{\EV}t}}{B} =_\X \TV{\EV}{\Subst{t}{x}B}
$ by \thitref{AFV}{G}.
\item
Universal quantification, right to left:
taking $t \eqdef x$ we have
$\TV{\EV}{A\WO{x}} \le_\X \TV{\EV}{\Subst{x}{x}B} = \TV{\EV}{B}$
for every $\EV$;
now for every $d$ we have
$\TV{\EV}{A\WO{x}} =_\X \TV{\EV\Ext{x}{d}}{A\WO{x}} \le_\X \TV{\EV\Ext{x}{d}}{B}$
so $\TV{\EV}{A\WO{x}} \le_\X \MAll_{d\in\Dom}\TV{\EV\Ext{x}{d}}{B}$.
\item
Existential quantification:
we proceed on falsity values following the pattern of universal quantification.
\end{itemize}
\end{proof}

The converse theorem holds too since
there is a model and an assignment
for which validity implies provability.

\begin{definition}\deflabel{AFS}
In the (weak) syntactical model $\MW$ we set:
\begin{itemize}
\item
the domain is $\Trm$;
\item
the worlds and their links come from the self-polarity
$\Tuple{\Frm, \Frm, \RW}$ where:
\begin{equation}\eqlabel{AFS}
A \RW B \quad \eqdef \quad A \Yld B\
\hbox{is provable in $\AF$};
\end{equation}
\item
the function are $\I^\MW_n t\S \eqdef \I_n t\S$;
\item
the positive relations are $\P^\MW_n t\S \eqdef \Subset{}{\P_n t\S}$;
\item
the negative relations are $\Q^\MW_n t\S \eqdef \Subset{}{\Q_n t\S}$.
\end{itemize}
Moreover, we set the identity assignment $\EI x \eqdef x$.
\end{definition}

We notice that $\RW$ is reflexive and transitive,
Moreover, it verifies the logical rules of $\AF$.

Firstly, we need to establish two important properties of the syntactical interpretation.

\begin{proposition}\thlabel{AFSV}
In the syntactical model and for the identity assignment we have:
\begin{enumerate}
\item\itlabel{AFSV}{A}
$\EE{\EI}t = t$;
\item\itlabel{AFSV}{B}
$\D C = \TV{\EI}{C}$ and $\FV{\EI}{C} = \U C$;
\end{enumerate}
\end{proposition}

\begin{proof}\
\begin{enumerate}
\item
We proceed by cases on $t$:
\begin{itemize}
\item
on variables:
$\EE{\EI}x = \EI x = x$;
\item
on function symbols:
$\EE{\EI} \I_n t\S = \I^\MW_n \EE{\EI} t\S \eqih \I^\MW_n t\S = \I_n t\S$.
\end{itemize}
\item
We proceed by cases on $C$
by invoking \itref{AFSV}{A}, \thitref{AFVP}{G}, and \thitref{BPS}{D}:
\begin{itemize}
\item
on positive and negative relation symbols:
$\FV{\EI}{\P_n t\S} = \UU \P^\MW_n \EE{\EI} t\S = \UU \P^\MW_n t\S =
 \UU \Subset{}{\P_n t\S} = \U \P_n t\S
$;
\item
on truth and falsity:
$\TV{\EI}{\LTop} = \C \Frm = \Frm = \Subset{A\in\Frm}{A \RS \LTop} = \D \LTop$;
\item
on conjunction and disjunction:\\
$\D B_1 = \TV{\EI}{B_1}$ and $\D B_2 = \TV{\EI}{B_2}$ yield
$\D (B_1 \LAmp B_2) =
 \D B_1 \SAnd \D B_2 =
 \TV{\EI}{B_1} \SAnd \TV{\EI}{B_2} =
 \TV{\EI}{B_1 \LAmp B_2}
$;
\item
on universal quantification and existential quantification
using \thitref{AFV}{G}:\\
$\D \Subst{t}{x}B = \TV{\EI}{\Subst{t}{x}}$ for each $t$ yields
$\D (\LAll{x}B) =
 \SAll_{t\in\Trm} \D \Subst{t}{x}B =
 \SAll_{t\in\Trm} \TV{\EI}{\Subst{t}{x}B} =\\
 \SAll_{t\in\Trm} \TV{\EI\Ext{x}{\EE{\EI}t}}{B} =
 \SAll_{t\in\Trm} \TV{\EI\Ext{x}{t}}{B} =
 \TV{\EI}{\LAll{x}B}
$.
\end{itemize}
\end{enumerate}
\end{proof}

Now we can establish a completeness theorem.

\begin{proposition}\thlabel{AFC}
For $A$ and $B$ having distinct free and bound variables,
if $\TV{\EV}{A} \R \FV{\EV}{B}$ holds for every model $\M$ and $\EV$
then the sequent $A \Yld B$ is provable in $\AF$.
\end{proposition}

\begin{proof}
For $\M \eqdef \MW$ and $\EV \eqdef \EI$ we have
$\TV{\EI}{A} \SLE \TV{\EI}{B}$ by \thitref{AFV}{C}.
So $A \SIn \D A \SLE \TV{\EI}{A} \SLE \TV{\EI}{B} \SLE \D B$
by \thitref{AFSV}{B}.
Thus $A \RW B$ as we claimed.
\end{proof}

Notice that since the syntactical model emerges from
a self-polarity associated with a partial order,
we can conclude that partial orders
give a sound and complete semantics to $\AF$.

Eventually, we give a semantic definition of an admissible rule.

\begin{definition}
A rule is admissible in $\AF$ when
it holds in the syntactical model $\MW$ for the assignment $\EI$.
\end{definition}

Examples of admissible rules include the following,
beside the rules of $\AF$ itself by \thref{AFS}
and the rules we give in \defref{CEL}.

\begin{proposition}\thlabel{AFA}
These rules are admissible in $\AF$:
\begin{enumerate}
\item\itlabel{AFA}{A}
cutL:
if $A \Yld C$ and $A_1 \LAmp C \LAmp A_2 \Yld B$
then $A_1 \LAmp A \LAmp A_2 \Yld B$;
\item\itlabel{AFA}{B}
cutR:
if $A \Yld B_1 \LPlus C \LPlus B_2$ and $C \Yld B$
then $A \Yld B_1 \LPlus B \LPlus B_2$.
\end{enumerate}
\end{proposition}

\begin{proof}
In every model $\M$ and for every assignment $\EV$, the following holds.
\begin{enumerate}
\item
If $\TV{\EV}{A} \SLE \TV{\EV}{C}$ and
$\TV{\EV}{A_1} \SAnd \TV{\EV}{C} \SAnd \TV{\EV}{A_2} \SLE \TV{\EV}{B}$ then
$\TV{\EV}{A_1} \SAnd \TV{\EV}{A} \SAnd \TV{\EV}{A_2} \SLE \TV{\EV}{B}$.
\item
We proceed by symmetry on falsity values following \thitref{AFA}{A}.
\end{enumerate}
\end{proof}

\section {A Model for Cut Elimination}\seclabel{CE}

To prove the cut elimination property for $\AF$
we must rephrase it, encapsulating the cut rule into eliminations.
By so doing, we obtain the following presentation of $\AF$,
which is based on inference figures \cite{CPGc}.

\begin{definition}\deflabel{CEL}
The rules of $\AF$ presented as inference figures are: 
\begin{center}\begin{tabular}{c}
Structural figures:\\[1pc]
\prftree[r]{id}{}{C \Yld C}\\[1pc]
\prftree[l]{substL}{A \Yld B\WO{x}}{\Subst{t}{x}A \Yld B\WO{x}}\quad
\prftree[r]{cut}{A \Yld C}{C \Yld B}{A \Yld B}\quad
\prftree[r]{substR}{A\WO{x} \Yld B}{A\WO{x} \Yld \Subst{t}{x}B}\\[1pc]
Logical figures:\\[1pc]
\prftree[l]{$\LZero$L}{}{\LZero \Yld B}\quad
\prftree[r]{$\LTop$R}{}{A \Yld \LTop}\\[1pc]
\prftree[l]{$\LPlus$L}{A_2 \Yld B}{A_1 \Yld B}{A_2 \LPlus A_1 \Yld B}\quad
\prftree[r]{$\LAmp$R}{A \Yld B_1}{A \Yld B_2}{A \Yld B_1 \LAmp B_2}\\[1pc]
\prftree[l]{$\LAmp$L2}{A_2 \Yld B}{A_2 \LAmp A_1 \Yld B}\quad
\prftree[l]{$\LAmp$L1}{A_1 \Yld B}{A_2 \LAmp A_1 \Yld B}\quad
\prftree[r]{$\LPlus$R1}{A \Yld B_1}{A \Yld B_1 \LPlus B_2}\quad
\prftree[r]{$\LPlus$R2}{A \Yld B_2}{A \Yld B_1 \LPlus B_2}\\[1pc]
\prftree[l]{$\LEx{}$L}{A \Yld B\WO{x}}{\LEx{x}A \Yld B\WO{x}}\quad
\prftree[r]{$\LAll{}$R}{A\WO{x} \Yld B}{A\WO{x} \Yld \LAll{x}B}\\[1pc]
\prftree[l]{$\LAll{}$L}{\Subst{t}{x}A \Yld B}{\LAll{x}A \Yld B}\quad
\prftree[r]{$\LEx{}$R}{A \Yld \Subst{t}{x}B}{A \Yld \LEx{x}B}
\end{tabular}\end{center}
Notice that we have arranged the rules and their labels
in such a way as to privilege symmetry and aesthetics.
\end{definition}

We recall that the term $t$ occurring in figure $\LAll{}$L and figure $\LEx{}$R
is known as the witness or the Skolem term.

\begin{proposition}
The presentations of $\AF$ in \defref{AFL} and \defref{CEL} are equivalent.
\end{proposition}

\begin{proof}
The figures for $\LTop$, $\LZero$, $\LAmp$ and $\LPlus$
are equivalent by cut to their definitional equations as proved in \cite{SBF00}.

Here we consider the case of $\LAll{}$, while the case of $\LEx{}$ runs symmetrically.

$\LAll{}$-elimination justifies \figref{$\LAll{}$L}:
when $A\WO{x}$ is $\LAll{x}B$, in which $x$ does not actually occur free,
the equation gives the axiom $\MALL{t\in\Trm} \LAll{x}B \Yld \Subst{t}{x}B$
and then the figure holds by cut.
\figref{$\LAll{}$L} justifies $\LAll{}$-elimination:
when $B$ is $\Subst{t}{x}A$,
the figure gives the axiom $\LAll{x}A \Yld \Subst{t}{x}A$
and then the elimination holds by \figref{cut}.
$\LAll{}$-introduction justifies \figref{$\LAll{}$R}:
assuming $A\WO{x} \Yld B$ and $t\in\Trm$,
\figref{substR} gives $A\WO{x} \Yld \Subst{t}{x}B$ and the introduction concludes.
\figref{$\LAll{}$R} justifies $\LAll{}$-introduction:
assuming $\MALL{t\in\Trm} A\WO{x} \Yld \Subst{t}{x}B$
and taking $x$ for $t$, we have $\Subst{x}{x}B = B$ and the figure concludes.
\end{proof}

Following \cite{Oka02}, we define a ``strong'' syntactical model of $\AF$
in which validity implies cut-free provability.

\begin{definition}\deflabel{CES}
The strong syntactical model $\MS$ of $\AF$ is $\MW$ of \defref{AFS}
but for the relation, which is:
\begin{equation}\eqlabel{CES}
A \RS B \quad \eqdef \quad A \Yld B\
\hbox{is provable according to \defref{CEL}
without cut or substitution figures}.
\end{equation}
\end{definition}

We stress that
$\RS$ is reflexive because of \figref{id}
and that it verifies the logical figures of \defref{CEL}.

Now we need to establish the main properties
of the strong syntactical interpretation.

Notice that we cannot invoke \thitref{AFSV}{B} because $\RS$ is not transitive.
Nonetheless, following \cite{Oka02}, we show that
the following weaker version of those statements is enough to prove completeness.

\begin{proposition}\thlabel{CESV}
In the strong syntactical model and for the identity assignment we have:
\begin{enumerate}
\item\itlabel{CESV}{A}
$C \SIn \TV{\EI}{C}$;
\item\itlabel{CESV}{B}
$\TV{\EI}{C} \SLE \D C$;
\item\itlabel{CESV}{C}
$C \SIn \FV{\EI}{C}$;
\item\itlabel{CESV}{D}
$\FV{\EI}{C} \SLE \U C$.
\end{enumerate}
In \itref{CESV}{B} and \itref{CESV}{D}
the inclusion is restricted to
the formulae without free variables bound in $C$.
\end{proposition}

\begin{proof}
We proceed by cases on $C$ invoking symmetry and \thitref{AFV}{D} with
$A \eqdef B \eqdef C$ and $\EV \eqdef \EI$.
\begin{itemize}
\item
\itref{CESV}{A} and \itref{CESV}{B}
for positive relation symbols:\\
$\TV{\EI}{\P_n t\S} = \C \EE{\EI} \P_n t\S = \C \P^\MS_n \EE{\EI} t\S = \C \P^\MS_n t\S$
by \thitref{AFSV}{A},
so \itref{CESV}{A} comes from $\P_n t\S \SIn \P^\MS_n t\S \SLE \C \P^\MS_n t\S$
and \itref{CESV}{B} comes from
$ \C \P^\MS_n t\S = \DD \U \P_n t\S \SLE \D \P_n t\S$
by \thitref{BPS}{A}.
\item
\itref{CESV}{A} and \itref{CESV}{B}
for truth:\\
$\TV{\EI}{\LTop} = \C \Frm = \Frm$,
so \itref{CESV}{A} is immediate
and \itref{CESV}{B} comes from introduction of truth.
\item
\itref{CESV}{A} for conjunction,
assuming $B_1 \SIn \TV{\EI}{B_1}$
and $B_2 \SIn \TV{\EI}{B_2}$,
we prove $B_1 \LAmp B_2 \SIn \TV{\EI}{B_1} \SAnd \TV{\EI}{B_2}$:\\
by \thitref{AFVP}{A} there exist $V_1$ and $V_2$ such that
$\TV{\EI}{B_1} = \SAll_{C \SIn V_1} \D C$ and
$\TV{\EI}{B_2} = \SAll_{C \SIn V_2} \D C$.
Thus,
$\TV{\EI}{B_1} \SAnd \TV{\EI}{B_2} =
  \SAll_{C \SIn V_1 \SOr V_2} \D C
$.
Moreover, for every $C$ if $B_1 \SIn \D C$ or $B_2 \SIn \D C$
then $B_1 \LAmp B_2 \SIn \D C$ by \figref{$\LAmp$L1} and \figref{$\LAmp$L2}.
So take $C \SIn V_1 \SOr V_2$.
On the one hand, if $C \SIn V_1$ then $B_1 \SIn \TV{\EI}{B_1}$ implies
$B_1 \SIn \D C$.
On the other hand, if $C \SIn V_2$ then $B_2 \SIn \TV{\EI}{B_2}$ implies
$B_2 \SIn \D C$.
Therefore, $B_1 \LAmp B_2 \SIn \D C$ in each case meaning that
$B_1 \LAmp B_2 \SIn \TV{\EI}{B_1} \SAnd \TV{\EI}{B_2}$ as we expected.
\item
\itref{CESV}{B} for conjunction,
assuming $\TV{\EI}{B_1} \SLE \D B_1$ and $\TV{\EI}{B_2} \SLE \D B_2$,
we prove $\TV{\EI}{B_1} \SAnd \TV{\EI}{B_2} \SLE \D (B_1 \LAmp B_2)$:\\
$\TV{\EI}{B_1} \SAnd \TV{\EI}{B_2} \SLE
 \D B_1 \SAnd \D B_2 \SLE
 \D (B_1 \LAmp B_2)
$ by \figref{$\LAmp$R}.
\item
\itref{CESV}{A} for universal quantification,
assuming $\Subst{t}{x}B \SIn \TV{\EI}{\Subst{t}{x}B}$,
we prove $\LAll{x}B \SIn \SAll_{t\in\Trm}\TV{\EI\Ext{x}{t}}{B}$:\\
by \thitref{AFVP}{A} for $t\in\Trm$ there exists $V_t$ such that
$\TV{\EI}{\Subst{t}{x}B} = \SAll_{C \SIn V_t} \D C$.
So,
$\SAll_{t\in\Trm} \TV{\EI\Ext{x}{t}}{B} =
 \SAll_{t\in\Trm} \TV{\EI}{\Subst{t}{x}B} =
 \SAll_{C\SIn(\SEx_{t\in\Trm}V_t)} \D C
$ by \thitref{AFV}{G}.
Moreover, for each $t$ and $C$
if $\Subst{t}{x}B \SIn \D C$
then $\LAll{x}B \SIn \D C$ by \figref{$\LAll{}$L}.
So, taking $C\SIn\SEx_{t\in\Trm}V_t$ there exists $t$ such that $C \SIn V_t$
by which $\Subst{t}{x}B \SIn \TV{\EI}{\Subst{t}{x}B}$ implies $\Subst{t}{x}B \SIn \D C$
and therefore $\LAll{x}B \SIn \D C$.
Indeed this means $\LAll{x}B \SIn \SAll_{t\in\Trm} \TV{\EI\Ext{x}{t}}{B}$.
\item
\itref{CESV}{B} for universal quantification,
with $\TV{\EI}{\Subst{t}{x}B} \SLE \D \Subst{t}{x}B$,
we prove $\SAll_{t\in\Trm}\TV{\EI\Ext{x}{t}}{B} \SLE \D \LAll{x}B$:\\
$\SAll_{t\in\Trm}\TV{\EI\Ext{x}{t}}{B} =
 \SAll_{t\in\Trm}\TV{\EI}{\Subst{t}{x}B} \SLE
 \SAll_{t\in\Trm}\D\Subst{t}{x}B \SLE
 \LAll{x}B
$ by \thitref{AFV}{G} and \figref{$\LAll{}$R}.
\item
As an alternative, we can prove \itref{CESV}{D} for conjunction as follows.
From $\FV{\EI}{B_1} \SLE \U B_1$ and $\FV{\EI}{B_2} \SLE \U B_2$
we want $\FV{\EI}{B_1 \LAmp B_2} \SLE \U (B_1 \LAmp B_2)$.
\figref{$\LAmp$L1} and \figref{$\LAmp$L2} give
$\U B_1 \SOr \U B_2 \SLE \U (B_1 \LAmp B_2)$ so by \thitref{AFVP}{B}
$\FV{\EI}{B_1 \LAmp B_2} = \UU \DD (\FV{\EV}{B_1} \SOr \FV{\EV}{B_2}) \SLE
 \UU \DD (\U B_1 \SOr \U B_2) \SLE \UU \DD \U (B_1 \LAmp B_2) = \U (B_1 \LAmp B_2)
$.
\end{itemize}
\end{proof}

Now we can establish a strong completeness theorem.

\begin{proposition}\thlabel{CEC}
For $A$ and $B$ having distinct free and bound variables,
if $\TV{\EV}{A} \R \FV{\EV}{B}$ holds for every model $\M$ and $\EV$
then the sequent $A \Yld B$ is provable in $\AF$ without the cut figure
or the substitution figures.
\end{proposition}

\begin{proof}
For $\M \eqdef \MS$ and $\EV \eqdef \EI$ we have
$\TV{\EI}{A} \SLE \TV{\EI}{B}$ by \thitref{AFV}{C}.
So $A \SIn \TV{\EI}{A} \SLE \TV{\EI}{B} \SLE \D B$
by \thitref{CESV}{A} and \thitref{CESV}{B}.
Thus $A \RS B$ as we claimed.
\end{proof}

Notice that since the strong syntactical model emerges from
a self-polarity associated with a reflexive relation,
we can conclude that reflexive relations
give a sound and complete semantics to $\AF$.

The propositions we just proved give
an immediate semantic proof of the cut elimination property for $\AF$.

\begin{proposition}\thlabel{CECE}
For $A$ and $B$ having distinct free and bound variables,
if $A \Yld B$ is provable
then it is also provable without the cut figure or the substitution figures.
\end{proposition}

\begin{proof}
If $A \Yld B$ is provable, then it is valid in any model by \thref{AFS};
thus it is provable without cut or substitution figures by \thref{CEC}.
\end{proof}

\section{A Model for Outermost Quantifier Elimination}\seclabel{QE}

Quantifier elimination for $\AF$,
which is the analogue of Herbrand's theorem \cite{Bus98, Mck20},
includes the immediate case of \thref{QEEA}.
In this section we wish to use our semantics to deal with
the more interesting case: $\LAll{x} A \Yld \LEx{y} B$.
Namely, we set up a family of so-called ``Herbrand's syntactical models'', and
we draw our conclusions knowing that a provable sequent is valid in these models.
Firstly, we need to set up some specific notation.

\begin{definition}\
\begin{itemize}
\item
We will use
$n$-ary conjunction $\LAMP$ ($\LTop$ when $n=0$) and
$n$-ary disjunction $\LPLUS$ ($\LZero$ when $n=0$).
\item
We will denote any connective ($\LAmp$ or $\LPlus$) with $\LC$,
while we will denote any quantifier ($\LAll{}$ or $\LEx{}$) with $\LQ{}$.
\end{itemize}
\end{definition}

\begin{definition}\deflabel{QEX}
For any formula $C$, any variable $x$ and any $t\S\in\Trm\S$
we define Herbrand's $\forall$-expansion $\XL{C}{x}{t\S}$
and Herbrand's $\exists$-expansion $\XR{C}{x}{t\S}$
as follows:
\begin{itemize}
\item
if $C$ is atomic, then
$\XL{C}{x}{t\S} \eqdef C$ and $\XR{C}{x}{t\S} \eqdef C$;
\item
$\XL{(C_1 \LC C_2)}{x}{t\S} \eqdef (\XL{C_1}{x}{t\S}) \LC (\XL{C_2}{x}{t\S})$ and
$\XR{(C_1 \LC C_2)}{x}{t\S} \eqdef (\XR{C_1}{x}{t\S}) \LC (\XR{C_2}{x}{t\S})$;
\item
$\XL{(\LQ{z}C)}{x}{v\S} \eqdef
\begin{cases}
\LAMP_{t \in t\S} \Subst{t}{x}C & \LQ{z} = \LAll{x} \\
 \LQ{z}C & \LQ{z} = \LEx{x} \\
 \LQ{z}(\XL{C}{x}{t\S}) & z \neq x \\
\end{cases}
$ and
$\XR{(\LQ{z}C)}{x}{v\S} \eqdef
\begin{cases}
\LPLUS_{t \in t\S} \Subst{t}{x}C & \LQ{z} = \LEx{x} \\
 \LQ{z}C & \LQ{z} = \LAll{x} \\
 \LQ{z}(\XR{C}{x}{t\S}) & z \neq x \\
\end{cases}
$.
\end{itemize}
\end{definition}

\begin{proposition}\thlabel{QEX}
For any $C\in\Frm$, variable $x$ and $t\S,t_1\S,t_2\S\in\Trm\S$ we have:
\begin{enumerate}
\item\itlabel{QEX}{A}
$C \Yld \XL{C}{x}{t\S}$ and $\XR{C}{x}{t\S} \Yld C$;
\item\itlabel{QEX}{B}
if $C$ is propositional, then
$\XL{C}{x}{t\S} = C = \XR{C}{x}{t\S}$;
\item\itlabel{QEX}{C}
if $t_1\S \SLE t_2\S$ then
$\XL{C}{x}{t_2\S} \Yld \XL{C}{x}{t_1\S}$ and
$\XR{C}{x}{t_1\S} \Yld \XR{C}{x}{t_2\S}$.
\end{enumerate}
\end{proposition}

\begin{proof}
We prove each claim by induction on $C$.
\begin{enumerate}
\item
We recall
$\LAll{x}C \Yld \LAMP_{t \in t\S} \Subst{t}{x}C$ and
$\LPLUS_{t \in t\S} \Subst{t}{x}C \Yld \LEx{x}C$.
\item
The claim is immediate.
\item
We recall
$\LAMP_{t \in t_2\S} \Subst{t}{x}C \Yld \LAMP_{t \in t_1\S} \Subst{t}{x}C$ and
$\LPLUS_{t \in t_1\S} \Subst{t}{x}C \Yld \LPLUS_{t \in t_2\S} \Subst{t}{x}C$.
\end{enumerate}
\end{proof}

\begin{proposition}\thlabel{QEEA}
If $A$, $B$ are formulae and $x$, $y$ are variables then
$A \Yld B$ implies $\XR{A}{x}{t\S} \Yld \XL{C}{x}{t\S}$
for each $v\S, w\S \in \Trm\S$.
Barendregt's convention for the variables in $A, B,v\S,w\S$ is assumed.
\end{proposition}

\begin{proof}
\thitref{QEX}{A} immediately gives:
$\XR{A}{x}{v\S} \Yld A \Yld B \Yld \XL{B}{y}{w\S}$.
\end{proof}

We stress that Barendregt's convention \cite{Brn85} ensures that
the variables $x$ and $y$ uniquely identify the quantifier to eliminate,
which is allowed not to exist.

\begin{definition}\deflabel{QEH}
For any formulae $C_1$, $C_2$ and variables $x$, $y$
Herbrand's syntactical model $\MH{C_1}{x}{C_2}{y}$ is $\MW$ of \defref{AFS}
but for the relation, which is:
\begin{equation}
A \RH B \quad \eqdef \quad
\MEX{v\S\in\Trm\S}\MEX{w\S\in\Trm\S} \TM{A}{v\S} \Yld \PL{B}{w\S}\
\text{is provable in $\AF$}
\end{equation}
where we define $\TM{A}{v\S}$ and $\PL{B}{w\S}$ as follows: 
\begin{equation}
\TM{A}{v\S} \equiv (\LAMP_{v \in v\S} \Subst{v}{x}C_1) \LAmp A; \qquad
\PL{B}{w\S} \equiv B \LPlus (\LPLUS_{w \in w\S} \Subst{w}{y}C_2).
\end{equation}
\end{definition}

\begin{proposition}\thlabel{QETP}
In the Herbrand's syntactical model $\MH{C_1}{x}{C_2}{y}$
for the functions $\TM{}{}$ and $\PL{}{}$ we have:
\begin{enumerate}
\item\itlabel{QETP}{A}
$\TM{A}{\Tuple{}} = A$ and $B = \PL{B}{\Tuple{}}$;
\item\itlabel{QETP}{B}
$\TM{(\Subst{t}{z}A)}{v\S} = \Subst{t}{z}(\TM{A}{v\S})$ and
$\PL{(\Subst{t}{z}B)}{w\S} = \Subst{t}{z}(\PL{B}{w\S})$
if $z$ occurs just in $A$ and $B$;
\item\itlabel{QETP}{C}
if $A \Yld B$ then $\TM{A}{v\S} \Yld \TM{B}{v\S}$ and $\PL{A}{w\S} \Yld \PL{B}{w\S}$;
\item\itlabel{QETP}{D}
$\TM{\LTop}{(v\S \SOr \Tuple{v})} \Yld \TM{(\Subst{v}{x}C_1)}{v\S}$ and
$\PL{(\Subst{w}{y}C_2)}{w\S} \Yld \PL{\LZero}{(\Tuple{w} \SOr w\S)}$;
\item\itlabel{QETP}{E}
if $t_1\S \SLE t_2\S$ then
$\TM{C}{t_2\S} \Yld \TM{C}{t_1\S}$ and
$\PL{C}{t_1\S} \Yld \PL{C}{t_2\S}$.
\end{enumerate}
\end{proposition}

\begin{proof}\
\begin{enumerate}
\item
$\LTop \LAmp A = A$ and $B = B \LPlus \LZero$.
\item
Substitution commutes with $\LAmp$ and $\LPlus$.
\item
$A \Yld B$ implies $C \LAmp A \Yld C \LAmp B$ and $A \LPlus C \Yld B \LPlus C$.
\item
$C \LAmp \LTop = C = \LZero \LPlus C$.
\item
We take the hint in the proof of \thitref{QEX}{C}.
\end{enumerate}
\end{proof}


\begin{proposition}\thlabel{QEH}
In the Herbrand's syntactical model $\MH{C_1}{x}{C_2}{y}$
for the relation $\RH$ we have:
\begin{enumerate}
\item\itlabel{QEH}{A}
if $A \Yld B$ then $A \RH B$,
that is $A \SIn \D B$ and $B \SIn \U A$;
\item\itlabel{QEH}{B}
if $A \RH C$ and $C \Yld B$ then $A \RH B$,
that is: if $C \Yld B$ then $\D C \SLE \D B$;
\item\itlabel{QEH}{C}
if $A \Yld C$ and $C \RH B$ then $A \RH B$
that is: if $A \Yld C$ then $\U C \SLE \U A$;
\item\itlabel{QEH}{D}
if $A \RH \Subst{w}{y}C_2$ then $A \RH \LZero$,
that is $\D \Subst{w}{y}C_2 \SLE \D \LZero$;
\item\itlabel{QEH}{E}
if $\Subst{v}{x}C_1 \RH B$ then $\LTop \RH B$,
that is $\U \Subst{v}{x}C_1 \SLE \U \LTop$;
\item\itlabel{QEH}{F}
if $A \RH B_1 \LAmp B_2$ then $A \RH B_1$ and $A \RH B_2$,
that is $\D (B_1 \LAmp B_2) \SLE \D B_1 \SAnd \D B_2$;
\item\itlabel{QEH}{G}
if $A_1 \RH B$ or $A_2 \RH B$ then $A_1 \LAmp A_2 \RH B$,
that is $\U A_1 \SOr \U A_2 \SLE \U (A_1 \LAmp A_2)$;
\item\itlabel{QEH}{H}
if $A_1 \LPlus A_2 \RH B$ then $A_1 \RH B$ and $A_2 \RH B$,
that is $\U (A_1 \LPlus A_2) \SLE \U A_1 \SAnd \U A_2$;
\item\itlabel{QEH}{I}
if $A \RH B_1$ or $A \RH B_2$ then $A \RH B_1 \LPlus B_2$,
that is $\D B_1 \SOr \D B_2 \SLE \D (B_1 \LPlus B_2)$;
\item\itlabel{QEH}{J}
if $A \RH \LAll{x}B$ then $A \RH \Subst{t}{x}B$ for each $t\in\Trm$,
that is $\D \LAll{x}B \SLE \SAll_{t\in\Trm} \D \Subst{t}{x}B$;
\item\itlabel{QEH}{K}
if $\Subst{t}{x}A \RH B$ then $\LAll{x}A \RH B$ for each $t\in\Trm$,
that is $\SEx_{t\in\Trm} \U \Subst{t}{x}A \SLE \U \LAll{x}A$;
\item\itlabel{QEH}{L}
if $\LEx{y}A \RH B$ then $\Subst{t}{y}A \RH B$ for each $t\in\Trm$,
that is $\U \LEx{y}A \SLE \SAll_{t\in\Trm} \U \Subst{t}{y}A$;
\item\itlabel{QEH}{M}
if $A \RH \Subst{t}{y}B$ then $A \RH \LEx{y}B$ for each $t\in\Trm$,
that is $\SEx_{t\in\Trm} \D \Subst{t}{y}B \SLE \D \LEx{y}B$.
\end{enumerate}
\end{proposition}

\begin{proof}\
\begin{enumerate}
\item
By \thitref{QETP}{A} $A \Yld B$ implies
$\TM{A}{\Tuple{}} \Yld \PL{B}{\Tuple{}}$ so take $v\S \eqdef w\S \eqdef \Tuple{}$.
\item
If $\TM{A}{v\S} \Yld \PL{C}{w\S}$ and $C \Yld B$
then $\PL{C}{w\S} \Yld \PL{B}{w\S}$ by \thitref{QETP}{C}
and we conclude by cut.
\item
We follow the pattern of \itref{QEH}{B}.
\item
If $\TM{A}{v\S} \Yld \PL{(\Subst{w}{y}C_2)}{w\S}$ then
$\TM{A}{v\S} \Yld \PL{\LZero}{(w\S \SOr \Tuple{w})}$ by \thitref{QETP}{D}.
\item
We follow the pattern of \itref{QEH}{D}.
\item
$B_1 \LAmp B_2 \Yld B_1$ and $B_1 \LAmp B_2 \Yld B_2$ are provable
so \itref{QEH}{B} concludes.
\item
We follow \itref{QEH}{F} applying \itref{QEH}{C}
\item
We follow the pattern of \itref{QEH}{G}.
\item
We follow the pattern of \itref{QEH}{F}.
\item
$\LAll{x}B \Yld \Subst{t}{x}B$ is provable for each $t\in\Trm$
so \itref{QEH}{B} concludes.
\item
We follow \itref{QEH}{J} applying \itref{QEH}{C}
\item
We follow the pattern of \itref{QEH}{K}.
\item
We follow the pattern of \itref{QEH}{J}.
\end{enumerate}
\end{proof}

On the other hand, we cannot say that
$A \RH B_1$ and $A \RH B_2$ imply $A \RH B_1 \LAmp B_2$
nor that
$A_1 \RH B$ and $A_2 \RH B$ imply $A_1 \LPlus A_2 \RH B$
because the sequents
$(B_1 \LPlus C) \LAmp (B_2 \LPlus C) \Yld (B_1 \LAmp B_2) \LPlus C$ and
$C \LAmp (A_1 \LPlus A_2) \Yld (C \LAmp A_1) \LPlus (C \LAmp A_1)$
are not valid in $\AF$.
Nonetheless, they are valid in other systems such as intuitionistic logic.

Notice that $\RH$ is reflexive by \thitref{QEH}{A}, but it is not transitive.
Thus, \thitref{BPS}{A}, \thitref{BPS}{I},
\thitref{AFVP}{D} and \thitref{AFSV}{A} hold,
but neither \thitref{AFSV}{B} nor \thref{CESV} hold in full.

\thref{CESV} states that in $\MS$ every formula is a left-formula as
well as a right formula according to the following definition,
but these two notions differ in a Herbrand's syntactical model.

\begin{definition}\deflabel{QELR}
In a syntactical model $\M$ a formula $C$ is:
\begin{itemize}
\item
a left formula, or l-formula, when $C \SIn \TV{\EI}{C}$ iff $\FV{\EI}{C} \SLE \U C$;
\item
a right formula, or r-formula, when $C \SIn \FV{\EI}{C}$ iff $\TV{\EI}{C} \SLE \D C$.
\end{itemize}
\end{definition}

The following result allows us to check if a formula is left or right
by reasoning inductively on its structure.

\begin{proposition}\thlabel{QELR}
In $\MH{C_1}{x}{C_2}{y}$ the following holds:
\begin{enumerate}
\item\itlabel{QELR}{A}
if $C$ is atomic then $C$ is l-formulae as well as a r-formula;
\item\itlabel{QELR}{B}
if $A_1$ and $A_2$ are l-formulae then so is $A_1 \LAmp A_2$;
\item\itlabel{QELR}{C}
if $B_1$ and $B_2$ are r-formulae then so is $B_1 \LPlus B_2$;
\item\itlabel{QELR}{D}
if $\Subst{t}{x}A$ is a l-formula or each $t\in\Trm$ then so is $\LAll{x}A$;
\item\itlabel{QELR}{E}
if $\Subst{t}{y}B$ is a r-formula or each $t\in\Trm$ then so is $\LEx{y}B$.
\end{enumerate}
\end{proposition}

\begin{proof}\
\begin{enumerate}
\item
The proof of \thref{CESV} applies in this case.
\item
The proof of \thref{CESV} applies in this case
because of \thitref{QEH}{G}.
\item
The proof of \thref{CESV} applies in this case
because of \thitref{QEH}{I}.
\item
The proof of \thref{CESV} applies in this case
because of \thitref{QEH}{K} and \thitref{AFV}{G}.
\item
The proof of \thref{CESV} applies in this case
because of \thitref{QEH}{M} and \thitref{AFV}{G}.
\end{enumerate}
\end{proof}

On the other hand, we cannot say that
$A_1 \LAmp A_2$ is a r-formula when so are $A_1$ and $A_2$
nor that $B_1 \LPlus B_2$ is a l-formula when so are $B_1$ and $B_2$.

The main result of the section
proves outermost quantifier elimination for the sequent
$\LAll{x} A \Yld \LEx{y} B$.

\begin{proposition}\thlabel{QEAE}
If $A, B \in \Frm$ and
if $\Subst{v}{x}A$ is a l-formula and $\Subst{w}{y}B$ is a r-formula
for each $v, w \in \Trm$ with respect to $\MH{A}{x}{B}{y}$
then there exist $v\S, w\S \in \Trm\S$ such that
$\LAll{x} A \Yld \LEx{x} B$ implies
$\LAMP_{v \in v\S} \Subst{v}{x}A \Yld \LPLUS_{w \in w\S} \Subst{w}{y}B$
(the midsequent \cite{CPGc}).
\end{proposition}

\begin{proof}
Being $\Subst{v}{x}A$ is a l-formula for each $v\in \Trm$,
\thitref{QEH}{E} gives
$\LTop \SIn \DD \U \Subst{v}{x}A \SLE \TV{\EI}{\Subst{v}{x}A}$,
so eventually $\LTop \SIn \TV{\EI}{\LAll{x}A}$ by \thitref{AFV}{G}.
On the other hand,
being $\Subst{w}{y}B$ is a r-formula for each $w\in\Trm$,
\thitref{QEH}{D} gives
$\TV{\EI}{\Subst{w}{y}B} \SLE \D \Subst{w}{y}B \SLE \D \LZero$,
so eventually $\TV{\EI}{\LEx{y}B} \SLE \DD \UU \D \LZero \SLE \D \LZero$
by \thitref{AFV}{G} and \thitref{AFVP}{C}.
Thus, $\LAll{x} A \Yld \LEx{x} B$ and \thref{AFS} give
$\LTop \SIn \TV{\EI}{\LAll{x}A} \SLE \TV{\EI}{\LEx{x}B} \SLE \D \LZero$
that is $\LTop \RH \LZero$, from witch the claim is immediate.
\end{proof}


Of course, using a variable $y$ not free in $B$,
we can eliminate the outermost quantifier from $\LAll{x} A \Yld B$ as well.
$B$ must be a r-formula with respect to $\MH{A}{x}{B}{y}$
and the previous proof applies because $B = \Subst{w}{y}B$ for each $w\in\Trm$.
Thus, $\TV{\EI}{B} \SLE \D \Subst{w}{y}B \SLE \D \LZero$ and
$\LPLUS_{w \in w\S} \Subst{w}{y}B$ is equivalent to $B$ provided that $w\S$ is not empty.

Clearly, with the same technique
we can eliminate the outermost quantifier from $A \Yld \LEx{y}B$ too.

By using the model $\MH{C \LAmp A}{x}{B}{y}$ we can even
eliminate the inner quantifier from $C \LAmp \LAll{x} A \Yld B$
where $x$ is not free in $C$ and $y$ is not free in $B$.
If $C$ is a l-formula as well as $\Subst{v}{x}A$ for each $v\in\Trm$, then
$\LTop \SIn \DD \U \Subst{v}{x} (C \LAmp A) =
 \DD \U (C \LAmp \Subst{v}{x} A) \SLE
 \TV{\EI}{C \LAmp \Subst{v}{x}A} =
 \TV{\EI}{C} \SAnd \TV{\EI}{\Subst{v}{x}A}
$ by \thitref{QELR}{B}.
so eventually
$\LTop \SIn \TV{\EI}{C} \SAnd \TV{\EI}{\LAll{x}A} =
 \TV{\EI}{C \LAmp \LAll{x}A}
$ since $\SAnd$ distributes over $\SAll$.


\section{Conclusion and Future Work}\seclabel{CO}

In this report, we present a semantics for
the additive fragment of of Sambin basic logic \cite{SBF00}, which we term $\AF$,
based on the symmetry between the truth value and the falsity value of a formula.
We use the semantics to prove some properties of $\AF$, claiming that
our proofs are simpler than the corresponding ones involving
the semantics based just on truth values.
To support our claim, we compare the proof of \thref{CESV} with
the proof of the Main Lemma 3.6 in \cite{Oka02}.
Okada must prove two statements for each logical construct,
whereas we must prove four statements for each logical construct.
But two statements are proved by symmetry, and
half of the logical constructs are handled by symmetry as well.
So, in the end, we do just half of the job with respect to Okada.
Moreover, as we show at the end of our proof,
falsity values allow us to simplify the proof in one case with respect to \cite{Oka02}.
On the other hand, we need the two statements of \thitref{AFV}{D},
which Okada does not need, but we just prove one of these
once and for all since the other is proved by invoking symmetry.
The reader can also compare the proof of \thref{AFS} and \thitref{AFSV}{B}
with the corresponding proofs in \cite{Gir87,Sam95,Mac01}.

Comparing our semantics (\defref{AFI}) of $\AF$ without quantifies,
which is based on an antitone connection,
with the semantics based on a phase space \cite{Gir87}
or a pretopology \cite{Sam95},
the following relations are straightforward.

\begin{proposition}
Concerning a sequent $A \Yld B$ in $\AF$ without quantifies, we can say:
\begin{enumerate}
\item
a phase space induces a polarity
on which the interpretations of $A \Yld B$ coincide;
\item
a polarity induces a pretopology
on which the interpretations of $A \Yld B$ coincide.
\end{enumerate}
\end{proposition}

\begin{proof}
The semantics of \cite{Gir87} and \cite{Sam95} do not include falsity
values, but \thitref{AFVP}{B} comes into play.
\begin{enumerate}
\item
A phase space induces the polarity we show in \secref{IN}.
\item
A polarity induces the pretopology derived from
the closure operator $\C_X$ of truth values. Namely we set:
\begin{equation}
x \Cov V \quad \eqdef \quad x \SIn \C_X V \quad \MIFF \quad \UU V \SLE \U x.
\end{equation}
\end{enumerate}
\end{proof}

We could extend the calculus $\AF$ with implicative formulae $A \LImp B$,
but the interpretation $\TV{\EV}{A \LImp B} \eqdef \TV{\EV}{A} \SImp \TV{\EV}{B}$
in the polarity on $\Tuple{X, Y, \R}$ does not work in general.
For each $V_1,V_2\SLE X$
the implication $V_1 \SImp V_2$ is not necessarily closed even if $V_1$ and $V_2$ are.
Moreover, the greatest closed subset $V \SLE X$ such that
$V \SAnd V_1 \SLE V_2$ may not exist.
In fact, if $V_1$ and $V_2$ are disjoint then $\MEmpty$ is the only choice for $V$
and $\MEmpty$ is not necessarily closed (\thref{BPP}).
A possible way out is to adapt the ideas of \cite{nbi1} as we show in \appref{AI}.

This report would naturally continue by
adding multiplicative constructs to the logical system and monoids to the semantics
as \cite{Mac01} proposes.
However, we observe that \cite{Mac01} insists on
setting the whole semantics on the truth values
and thus misses the benefit of the falsity values,
which is the main point of our approach.

When the multiplicative implication
(that is, for instance, the linear implication $\LPop$)
will be considered,
we expect the following to hold with respect to \defref{QELR}:
if $A$ is a r-formula and $B$ is a l-formula then $A \LPop B$ is a l-formula,
if $A$ is a l-formula and $B$ is a r-formula then $A \LPop B$ is a r-formula.

We also expect to generalize our $\LAll{}$--$\LEx{}$ elimination (\thref{QEAE})
towards Herbrand's theorem.

\section*{Acknowledgments}

I would like to thank and dedicate this work to Giulia Battilotti
for having suggested that, in the context of Sambin basic logic
a formula should have a falsity value as well as a truth value.

\bibliographystyle{plain}
\bibliography{logic,references}

\appendix

\section{A Note on Additive Implication}\seclabel{AI}

The additive implication \cite{nbi1}
is a logical connective with two main features.
Firstly, its definitional equation justifies the inference rules
that \cite{SBF00} postulates for implication.
Secondly, a set-based model for the additive fragment of basic logic
does not need additional structure to interpret an implicative formula.
We stress that, on the contrary, a model for linear implication,
which we term multiplicative, necessarily requires a dedicated semigroup.

In this section we explore how the additive implication fits
in the semantics we developed.
To this end, we consider the models $\M$ in which
$\X = \Parts X$ (the world of truth) and
$\Y = \Parts Y$ (the world of falsity) for two sets $X$ and $Y$.
Notice that these include the syntactical models
of \secref{AF}, \secref{CE}, \secref{QE}.

\begin{definition}
Adapting the definitions in \cite{nbi1}
to \defref{AFL} and \defref{AFI} we set the following.
\begin{itemize}
\item
An implicative formula has the form: $A \LImp B$;
\item
The definitional equation of implication is:
$A \LImp B \Yld C$ iff ($A \Yld B$ implies $\LTop \Yld C$),\\
we stress that the ``implies'' gets its meaning from the ``iff'',
which originates in \cite{SBF00};
\item
The interpretation of an implicative formula in $\M$ is:\\
$\FV{\EV}{A \LImp B} \eqdef
 \Subset{y \in Y}{\TV{\EV}{A} \SLE \TV{\EV}{B} \MIMPLIES y \SIn \FV{\EV}{\LTop}}
$ and
$\TV{\EV}{A \LImp B} \eqdef \DD \FV{\EV}{A \LImp B}$.
\end{itemize}
\end{definition}
Intuitively, if $\TV{\EV}{A} \SLE \TV{\EV}{B}$ then
$\FV{\EV}{A \LImp B} = \FV{\EV}{\LTop}$ else $\FV{\EV}{A \LImp B} = \FV{\EV}{\LZero}$.

With the next result, we extend
\thitref{AFV}{A}, \thitref{AFV}{G}, \thref{AFS}, \thitref{AFSV}{B}
to implication.
On the other hand,
extending \secref{CE} and \secref{QE} is not straightforward.
Therefore, given that implication is not a main topic of this report,
we prefer to leave the issue to future investigation.

\begin{proposition}\
\begin{enumerate}
\item
$\FV{\EV}{A \LImp B}$ is closed in $\Y$,
therefore $\TV{\EV}{A \LImp B}$ is closed in $\X$;
\item
$\FV{\EV}{\Subst{t}{x}C} =_\Y \FV{\EV\Ext{x}{\EE{\EV}t}}{C}$
holds for $C = A \LImp B$ under inductive hypotheses on $A$ and $B$;
\item
The definitional equation of implication is valid for every $\M$ and $\EV$;
\item
In the syntactical model $\MW$ and for the identity assignment
we have $\FV{\EI}{A \LImp B} = \U (A \LImp B)$.
\end{enumerate}
\end{proposition}

\begin{proof}\
\begin{enumerate}
\item
To prove $\C_Y \FV{\EV}{A \LImp B} \SLE \FV{\EV}{A \LImp B}$,
we take $y \SIn \C_Y \FV{\EV}{A \LImp B}$, we assume $\TV{\EV}{A} \SLE \TV{\EV}{B}$
and we prove $y \SIn \FV{\EV}{\LTop}$.
The assumption gives $\FV{\EV}{A \LImp B} = \FV{\EV}{\LTop}$
so $y \SIn \C_Y \FV{\EV}{\LTop} \SLE \FV{\EV}{\LTop}$.
\item
$\FV{\EV}{\Subst{t}{x}(A \LImp B)} =_\Y
 \FV{\EV}{(\Subst{t}{x}A) \LImp (\Subst{t}{x}B)} =_\Y
 \Subset{y \in Y}{\TV{\EV}{\Subst{t}{x}A} \SLE \TV{\EV}{\Subst{t}{x}B} \MIMPLIES y \SIn \FV{\EV}{\LTop}} \eqih_\Y
 \Subset{y \in Y}{\TV{\EV\Ext{x}{\EE{\EV}t}}{A} \SLE \TV{\EV\Ext{x}{\EE{\EV}t}}{B} \MIMPLIES y \SIn \FV{\EV\Ext{x}{\EE{\EV}t}}{\LTop}} =_\Y
 \FV{\EV\Ext{x}{\EE{\EV}t}}{A \LImp B}
$.
Notice that $\FV{\EV}{\LTop} =_\Y \FV{\EV\Ext{x}{\EE{\EV}t}}{\LTop}$
because $\LTop$ has no free variables.
\item
We prove $\FV{\EV}{C} \SLE \FV{\EV}{A \LImp B}$ iff
($\TV{\EV}{A} \SLE \TV{\EV}{B}$ implies $\FV{\EV}{C} \SLE \FV{\EV}{\LTop}$).
In fact, for every $W \SLE Y$ we have
$W \SLE \FV{\EV}{A \LImp B}$ iff
($\TV{\EV}{A} \SLE \TV{\EV}{B}$ implies $W \SLE \FV{\EV}{\LTop}$)
and we take $\FV{\EV}{C}$ as $W$.
\item
$\FV{\EI}{A \LImp B} =
 \Subset{C \in \Frm}{\TV{\EI}{A} \SLE \TV{\EI}{B} \MIMPLIES C \SIn \FV{\EI}{\LTop}} \eqih
 \Subset{C \in \Frm}{\D A \SLE \D B \MIMPLIES C \SIn \U \LTop} =
 \Subset{C \in \Frm}{A \Yld B \MIMPLIES \LTop \Yld C} =
 \Subset{C \in \Frm}{A \LImp B \Yld C} =
 \U (A \LImp B)
$.
\end{enumerate}
\end{proof}

\section{A Note on Localization}\seclabel{FT}

Following \cite{Sam25},
a precover relation $\Cov$ on a set $X$ induces a formal topology on $X$
when it is localized, that is:

\begin{definition}\deflabel{FTL}
If $X$ is a set and $\C$ a closure operator on $\Parts X$ then
for each $V_1,V_2 \SLE X$ we set:
\begin{equation}
x_1 \DL x_2 \eqdef \C x_1 \SAnd \C x_2 \qquad
V_1 \DL V_2 \eqdef \SEx \Subset{x_1 \DL x_2}{x_1 \SIn V_1 \MAND x_2 \SIn V_2}
\end{equation}
and we say that the precover $\Cov$ induced by $\C$ on $X$ is localized when
for each $V_1,V_2,V \SLE X$:
\begin{equation}\eqlabel{BPLCov}
V_1 \Cov V_2 \MIMPLIES V_1 \DL V \Cov V_2 \DL V.
\end{equation}
\end{definition}

We may ask when the precovers induced by a polarity are localized.
The next result gives a sufficient condition for this,
which we term compatibility.

\begin{definition}\deflabel{FTC}
In the polarity on $\Tuple{X, Y, \R}$ let
$\I$ of type $\Parts X \to \Parts Y$ and
$\J$ of type $\Parts Y \to \Parts X$ such that:
\begin{equation}\eqlabel{BPCC}
V \SLE \J \I V; \quad
W \SLE \I \J W; \qquad
\I V \SLE \SEx \Subset{\I x}{x \SIn V}; \quad
\J W \SLE \SEx \Subset{\J y}{y \SIn W}.
\end{equation}
So, we set two conditions:
\begin{itemize}
\item
$X$-compatibility: $V_1 \DL V_2 \SLE \DD W$ implies $W \DL \I V_2 \SLE \UU V_1$;
\item
$Y$-compatibility: $W_1 \DL W_2 \SLE \UU V$ implies $V \DL \J W_2 \SLE \DD W_1$.
\end{itemize}
\end{definition}

The next result links compatibility to localization.

\begin{proposition}\thlabel{FTC}
Under the assumptions of \defref{FTC}:
\begin{enumerate}
\item\itlabel{FTC}{A}
each compatibility is equivalent to its restriction on elements;
\item\itlabel{FTC}{B}
each compatibility implies the converse of the other;
\item\itlabel{FTC}{C}
both compatibilities imply both localizations of \eqref{BPLCov} on $X$ and $Y$;
\item\itlabel{FTC}{D}
the functions $\UU$ and $\DD$ satisfy \eqref{BPCC}.
\end{enumerate}
\end{proposition}

\begin{proof}\
\begin{enumerate}
\item
We can obtain $X$-compatibility from its restriction to elements, that is:
\begin{equation}\eqlabel{FTCa}
x_1 \DL x_2 \SLE \D y\ \MIMPLIES\ y \DL \I x_2 \SLE \U x_1.
\end{equation}
In fact choose $ y \SIn W $, $ y_2 \SIn \I V_2 $ and $ x_1 \SIn V_1 $ at will,
then there exists $ x_2 \SIn V_2 $ such that $ \I x_2 = y_2 $
Now the assumption $V_1 \DL V_2 \SLE \DD V$ provides
$x_1 \DL x_2 \SLE \D y$ that \eqref{FTCa} turns into $y \DL y_2 \SLE \U x_1$,
from which we easily derive $W \DL \I V_2 \SLE \UU V_1$.
A similar argument proves the symmetric claim for $Y$-compatibility.
\item
$Y$-compatibility yields converse $X$-compatibility that is:
\begin{equation}\eqlabel{FTCb}
W \DL \I V_2 \SLE \UU V_1\ \MIMPLIES\ V_1 \DL V_2 \SLE \DD W.
\end{equation}
In fact, $Y$-compatibility applied to the premise gives
$V_1 \DL \J \I V_2 \SLE \DD W$
and $V_1 \DL V_2 \SLE V_1 \DL \J \I V_2$ because $V_2 \SLE \J \I V_2$.
We obtain converse $Y$-compatibility from $X$-compatibility by means of a similar argument.
\item
Compatibilities imply $X$-localization.
To have $\UU (V_2 \DL V) \SLE \UU (V_1 \DL V)$ from $\UU V_2 \SLE \UU V_1$
take $y \SIn \UU (V_2 \DL V)$ iff $V_2 \DL V \SLE \D y$.
Now $X$-compatibility gives $y \DL \I V \SLE \UU V_2 \SLE \UU V_1$
and then converse $ X $-compatibility provides
$V_1 \DL V \SLE \D y$ iff $y \SIn \UU (V_1 \DL V)$ as wanted.
$Y$-localization is also obtained in this way.
\item
The claim follows from \thitref{ACE}{A} and from
the definition of $\UU$ and $\DD$ in \thref{BPPP}.
\end{enumerate}
\end{proof}

\thitref{FTC}{D} provides a choice for $\I$ and $\J$ satisfying \defref{FTC},
but other choices are available in some cases.
For example, for the self-polarity on a symmetric relation,
as in a phase space,
both $\I$ and $\J$ can be the identity
and compatibility takes the form that justifies its name:
\begin{equation}
(V_1 \DL V_2) \POR W\ \MIMPLIES\ V_1 \POR (V_2 \DL W)
\end{equation}
by defining $V \POR W$ as $V \SLE W\PO$ iff $W \SLE V\PO$ iff $W \POR V$
and keeping in mind that $\DL$ is commutative.

\section{A Note on Compatible Interior Operators}\seclabel{CI}

In this section we consider a polarity $\B \eqdef \Tuple{X,Y,\R}$
and we prove that there exists an interior operator $\K_X$
compatible with $\C_X$ according to \cite{Sam25}.

\begin{proposition}\thlabel{CII}
Taking the polarity $\B \eqdef \Tuple{X,Y,\R}$ and setting for $V \SLE X$:
\begin{equation}\eqlabel{CIi}
\K_X V \quad \eqdef \quad \SEx_{y \in Y} \Subset{\SNot \D y}{\SNot \D y \SLE V}
\end{equation}
the following holds for $V_1, V_2 \SLE X$:
\begin{enumerate}
\item\itlabel{ICI}{A}
$\K_X$ is an interior operator, that is:
$\K_X V_1 \SLE V_2 \MIFF \K_X V_1 \SLE \K_X V_2$;
\item\itlabel{CII}{B}
$\K_X$ is classically compatible with $\C_X$, that is:
$\K_X V_1 \SOL \C_X V_2 \MKIMPLIES \K_X V_1 \SOL V_2$.
\end{enumerate}
\end{proposition}

\begin{proof}
Firstly, we justify \eqref{CIi} observing that
$\SNot \D y \SLE V$ is classically equivalent to $\SNot V \SLE \D y$.
Therefore, $\K_X V$ is classically equivalent to $\SNot \C_X \SNot V$
by \thref{BPC}. Thus, $\K_X$ and $\C_X$ are classically compatible
in the topological sense.
Secondly, we prove our claims.
\begin{enumerate}
\item
We verify the conditions of \thref{CLE}.
Shrinking is immediate.
Isotone: if $V_1 \SLE V_2$ and $x \SIn \K_X V_1$ then
there exists $y \in Y$ such that $x \SIn \SNot \D y \SLE V_1 \SLE V_2$ so
$x \SIn \K_X V_2$.
Open: if $x \SIn \K_X V$ then
there exists $y \in Y$ such that $x \SIn \SNot \D y \SLE V$;
so we conclude by proving $\SNot \D y \SLE \K_I V$ that is:
if $x_0 \SIn \SNot \D y$ then there exists $y_0 \in Y$ such that $x_0 \SIn \SNot \D y_0 \SLE V$;
now take $y_0 \eqdef y$.
\item
If $\K_X V_1 \SOL \C_X V_2$ then there exist $x \in X$ and $y_1 \in Y$ such that
$x \SIn \SNot \D y_1 \SLE V_1$ and
$x \in \D y_2$ for every $y_2 \in Y$ such that $V_2 \SLE \D y_2$.
So $V_2 \SLE \D y_1$ is impossible.
Hence, classically, $\SNot \D y_1 \SOL V_2$ that yields $\K_X V_1 \SOL V_2$.
\end{enumerate}
\end{proof}

\section{A Note on Kripke Semantics for Intuitionistic Logic}\seclabel{KI}

In this section, we recall
Kripke semantics for propositional intuitionistic logic \cite{Kri65}
and we use the self-polarity originating from disequality on the worlds
to build our version of a Kripke model for a suitable subsystem of $\AF$.

\begin{definition}\deflabel{KI}
In the following, we present Kripke semantics for propositional intuitionistic logic.
\begin{itemize}
\item
To be consistent with the rest of this report, let's assume that the
language of propositional intuitionistic logic consists of the constructs:
$\P_n$ ($0$-ary atomic formulae), $\LZero$, $\LAmp$, $\LPlus$, $\LPop$.
\item
A Kripke model $\KM \eqdef \Tuple{\KW, \le, \KR}$ consists of
a set $\KW$,
a partial order $\le$ in $\KW$,
and a relation $\KR$ in $\KW \times \Nat$.
\item
We require the heredity condition:
\begin{equation}\eqlabel{KIh}
\MALL{w_1\in\KW}\MALL{w_2\in\KW}\MALL{n\in\Nat}
w_1 \KR n \MAND w_1 \le w_2 \MIMPLY w_2 \KR n.
\end{equation}
\item
We extend the the relation $\KR$ to formulae thus:
\begin{itemize}
\item
$w \KR \P_n$ iff $w \KR n$;
\item
$w \KR \LZero$ iff false;
\item
$w \KR C_1 \LAmp C_2$ iff $w \KR C_1$ and $w \KR C_2$;
\item
$w \KR C_1 \LPlus C_2$ iff $w \KR C_1$ or $w \KR C_2$;
\item
$w \KR C_1 \LPop C_2$ iff $w_0 \KR C_1$ implies $w_0 \KR C_2$
for all $w_0$ such that $w \le w_0$.
\end{itemize}
\item
The formula $C$ is valid in $\KM$ when $w \KR C$ for all $w$.
\item
The sequent $C_1, \ldots C_n \Yld C$ is valid in $\KM$
when the formula $(\LAMP_{i=1}^n C_i) \LPop C$ is valid in $\KM$.
\item
It is convenient to set the shorthand $\D C \eqdef \Subset{w\in\KW}{w \KR C}$.
\end{itemize}
\end{definition}

Intuitively, $w \SIn \KW$ is a world,
$w_1 \le w_2$ means $w_2$ is accessible from $w_1$, and
$w \KR n$ means $\P_n$ is true in $w$.

The next lemma shows we can extend the heredity condition to every formula.

\begin{proposition}\thlabel{KIH}
In every model $\KM$ and for every formula $C$ we have:
$w_1 \KR C$ and $w_1 \le w_2$ imply $w_2 \KR C$.\\
This is to say that $\D C$ is an ideal (\defref{BPI})
in the partially ordered set $\Tuple{\KW, \ge}$.
\end{proposition}

\begin{proof}
We proceed by induction on the structure of $C$.
\begin{itemize}
\item
if $C$ is a positive atomic formula, we conclude by the heredity condition.
\item
if $C$ is $\LZero$, the claim is immediate.
\item
If $C$ is $C_1 \LAmp C_2$ or $C_1 \LPlus C_2$, the claim is immediate
by the inductive hypotheses on $C_1$ and $C_2$.
\item
If $C$ is $C_1 \LPop C_2$, suppose $w_1 \KR C_1 \LPop C_2$.
Now assume $w_1 \le w_2$, $w_2 \le w$, and $w \KR C_1$, then
$w_1 \le w$ by transitivity, thus $w \KR C_2$.
So we proved $w_2 \KR C_1 \LPop C_2$ as expected,
without using inductive hypotheses.
\end{itemize}
\end{proof}

If we restrict ourselves to
the sequents $A \Yld B$ of the calculus $\AF$,
we can link Kripke semantics of \defref{KI} to our our semantics of \secref{AF}
by means of the next \thref{KIP}.

\begin{proposition}\thlabel{KIP}
Given a model $\KM$ we build the model $\MK{\KM}$
from the self-polarity $\Tuple{\KW, \KW, \neq}$
and we set $\P^{\MK{\KM}}_n \eqdef \D \P_n$.
Given that $\neq$ is symmetric, we indicate both links of the polarity with $\SS$.
In this setting, we don't need the domain $\Dom$, and we have:
\begin{enumerate}
\item\itlabel{KIP}{A}
if $W \SLE \KW$ then $\SS W = \SNot W$;
\item\itlabel{KIP}{B}
classically, every $W \SLE \KW$ is closed, that is: $\SS \SS W = W$;
\item\itlabel{KIP}{C}
classically, $\TV{a}{C} = \D C$ and $\FV{a}{C} = \SNot \D C$;
\item\itlabel{KIP}{D}
classically, $A \Yld B$ is valid in $\KM$ iff $A \Yld B$ is valid in $\MK{\KM}$.
\end{enumerate}
\end{proposition}

\begin{proof}\
\begin{enumerate}
\item
$\SS W = \Subset{w_2\in\KW}{\MALL{w_1 \SIn W} w_1 \neq w_2} =
 \Subset{w_2\in\KW}{w_2 \SIn \SNot W} = \SNot W
$.
\item
By \itref{KIP}{A}, $\SS \SS W = \SNot \SNot W$.
\item
We proceed by induction the structure of $C$, considering \itref{KIP}{A}:
\begin{itemize}
\item
for a positive atomic formula: the first claim comes from \itref{KIP}{B};
\item
for falsity: the second claim comes from \itref{KIP}{B};
\item
for conjunction: the first claim is immediate using the inductive hypotheses;
\item
for disjunction: for the second claim we need De Morgan laws on complementation.
\end{itemize}
\item
$A \Yld B$ valid in $\KM$ iff
$A \LPop B$ valid in $\KM$ iff
$\D A \SLE \D B$ iff (by \itref{KIP}{C})
$\TV{a}{A} \SLE \TV{a}{B}$ iff
$A \Yld B$ valid in $\MK{\KM}$.
\end{enumerate}
\end{proof}

The model $\MK{\KM}$ originates from
the general construction we justify in \secref{IN}.
Here, classical logic comes into play because Kripke semantics is
focused just on the truth values, and the model $\KM$ lacks a relation,
dual with respect to $\KR$,
for expressing the falsity values without the help of negation.

\newpage

\section{Summary of Notation}

For the reader's convenience, we list all notations we used in this report.

\begin{multicols}{2}
\notation{$\eqdef$}{equal by definition}
\notation{$=$, $\eqih$, $\neq$}{equal, equal by ind. hypothesis, not equal}
\notation{$\eqext$}{equal by extensionality}
\notation{$\le$, $\ge$}{partial order}
\notation{$\Cov$}{precover relation}
\notation{$\XL{}{}{}$, $\XR{}{}{}$}{Herbrand's $\LAll{}$-expansion, $\LEx{}$-expansion}
\notation{$\MAnd$, $\MOr$, $\MImp$, $\MXcl$, $\MNot$}{lattice operators}
\notation{$\MAll$, $\MEx$}{lattice infinitary operators}
\notation{$\MEmpty$}{empty family, empty subset}
\notation{$\SAnd$, $\SOr$, $\SImp$, $\SNot$}{subset operators}
\notation{$\SAll$, $\SEx$}{subset infinitary operators}
\notation{$\SLE$, $\SLT$, $\SOL$}{subset relations}
\notation{$\in$, $\SIn$}{class membership, subclass membership}
\notation{$\Subset{\ldots}{\ldots}$, $\Subset{}{\ldots}$}{explicit subset, singleton}
\notation{$\Tuple{\ldots}$}{tuple}
\notation{$\PI$}{principal ideal}
\notation{$\D$, $\U$, $\DD$, $\UU$, $\DDD$, $\UUU$}{connection links, basic pair links}
\notation{$\SS$}{link of a symmetric self-connection}
\notation{$\DL$}{localization function}
\notation{$\diamond$, $\Box$}{Sambin notation for basic pair operators}
\notation{$\Fun{}$}{explicit function}
\notation{$\to$}{function type constructor}
\notation{$\LTop$, $\LZero$, $\LAmp$, $\LPlus$, $\LAll{}$, $\LEx{}$, $\LImp$}{additive constructs}
\notation{$\LAMP$, $\LPLUS$}{n-ary additive constructs}
\notation{$\LBot$, $\LTimes$, $\LPop$, $\LNot$}{multiplicative constructs}
\notation{$\PBot$}{subset of antiphases, phase orthogonal relation}
\notation{$U\PO$, $U\PDO$}{phase orthogonal, double orthogonal}
\notation{$\PTimes$, $\POne$}{monoidal composition, monoidal unit}
\notation{$\TM{A}{v\S}$, $\PL{B}{w\S}$}{multiple conjunction, disjunction}
\notation{$\Yld$}{sequent relation}
\notation{$\R$, $\RH$, $\RS$, $\RW$}{binary relations for models}
\notation{$\KR$}{forcing in $\KM$}
\notation{$\Subst{t}{x}C$}{metalinguistic substitution of $t$ for $x$ in $C$}
\notation{$C\WO{z}$}{$C$ in which $z$ is not free}
\notation{$\FV{\EV}{C}$, $\TV{\EV}{C}$}{falsity value, truth value}

\notation{$\AF$}{additive fragment of Sambin basic logic}
\notation{$A$, $B$, $C$}{formula: element of $\Frm$}
\notation{$\EV$}{assignment for syntactic variables}
\notation{$\EV\Ext{x}{d}$}{constrained assignment for variables}
\notation{$\MBot$, $\MTop$}{lattice infimum, lattice supremum}
\notation{$\C$, $\K$}{closure operator, interior operator}
\notation{$\Dom$}{model domain}
\notation{$d$}{element of $\Dom$}
\notation{$\EE{\EV}$}{evaluation for terms and atomic formulae}
\notation{$\F$}{set indexed family}
\notation{$\Frm$}{set of formulae}
\notation{$\I$, $\J$}{function}
\notation{$\G$, $\H$}{antitone connection}
\notation{$\EI$}{identity assignment for variables}
\notation{$\KM$}{Kripke model}
\notation{$\M$}{model}
\notation{$\MK{\KM}$}{our version of the Kripke model $\KM$}
\notation{$\MH{C_1}{x}{C_2}{y}$}{Herbrand's syntactical model}
\notation{$\MS$, $\MW$}{strong, weak syntactical model}
\notation{$\Nat$}{set of the natural number}
\notation{$n$}{natural number: element of $\Nat$}
\notation{$\Parts X$}{class of the subsets of $X$}
\notation{$\B$}{polarity}
\notation{$\P$, $\Q$}{positive relation, negative relation}
\notation{$\LQ{}$, $\LC$}{generic quantifier, generic additive connective}
\notation{$\Trm$}{set of terms}
\notation{$t$, $u$, $v$, $w$}{term: element of $\Trm$}
\notation{$t\Prime$}{term we derive from $t$ to prove \thitref{AFV}{G}}
\notation{$\V$, $\W$, $\X$, $\Y$}{class}
\notation{$V$, $W$}{subset}
\notation{$\KW$}{set of the worlds in $\KM$}
\notation{$w$}{element of $\W$ or $\KW$}
\notation{$X$, $Y$}{set}
\notation{$x$}{element of $\X$ or $X$, syntactic variable}
\notation{$y$}{element of $\Y$ or $Y$, syntactic variable}
\notation{$z$}{syntactic variable}

\notation{$\ldots\S$}{superscript tuple indicator}

\end{multicols}

\end{document}